\documentclass[11pt,a4paper]{article}
\pdfoutput=1
\usepackage{jheppub}
\usepackage{latexsym,amsfonts,amsmath,amssymb}
\usepackage{bbm}
\usepackage{empheq}
\usepackage{graphicx}
\usepackage{color}
\usepackage{caption}
\usepackage{subcaption}
\usepackage{mathrsfs}
\usepackage[normalem]{ulem}
\usepackage{comment}
\usepackage{url}
\usepackage{slashed}
\usepackage{tabu}
\usepackage{multirow}

\usepackage{mathtools}

\usepackage{amsxtra,graphics,epsfig,bm,tikz,xfrac,lscape}
\usetikzlibrary{decorations.pathmorphing}
\usetikzlibrary{decorations.markings}
\usetikzlibrary{arrows, decorations.markings, calc, fadings, decorations.pathreplacing, patterns, decorations.pathmorphing, positioning}

\usetikzlibrary{positioning,shapes}
\usetikzlibrary{chains}
\usetikzlibrary{arrows,fit,decorations.pathreplacing}
\tikzstyle{every picture}+=[remember picture]
\tikzstyle{na} = [baseline=-.5ex]

\newcommand\cA{{\cal A}}

\newcommand\cC{{\cal C}}
\newcommand\cD{{\cal D}}

\newcommand\cF{{\cal F}}
\newcommand\cG{{\cal G}}

\newcommand\cL{{\cal L}}

\newcommand\cN{{\cal N}}

\newcommand{\Dslash}{\; \ensuremath \raisebox{0.03cm}{\slash}\hspace{-0.28cm} D}

\newcommand{\half}{\frac{1}{2}}

\newcommand{\nn}{\nonumber}

\def\i{\mathrm{i}}

\def\beqa{\begin{eqnarray}}
\def\eeqa{\end{eqnarray}}
\def\be{\begin{equation}}
\def\ee{\end{equation}}
\def\bse{\begin{subequations}}
\def\ese{\end{subequations}}

\newcommand{\bem}{\begin{pmatrix}}
\newcommand{\eem}{\end{pmatrix}}

\renewcommand{\=}{\;  = \;}
\def\+{\, + \,}

\def\bar{\overline}
\def\ads2{AdS$_2$}
\def\ss2{S$^2$}

\def\rt2{\sqrt{2}}

\def\ve{\varepsilon}

\newcommand{\Maj}{{\scriptscriptstyle\mathrm{M}}}
\newcommand{\SM}{{\scriptscriptstyle\mathrm{SM}}}

\newcommand{\ba}{\begin{array}}
\newcommand{\ea}{\end{array}}

\title{
$\mathcal{N}=2$ supersymmetry on manifolds with boundary: \\
Projectors and chiral density formulae
}

\author{Alfredo Gonz\' alez Lezcano$^{b}$} 
\author{and Imtak Jeon$^{a}$}

\affiliation[a]{School of Science, Huzhou Normal University, Huzhou 313000, Zhejiang, China  }
\affiliation[b]{Dipartimento di Fisica e Astronomia ``Galileo Galilei'', Universit\`a di Padova, Via Marzolo 8, 35131 Padova, Italy. }

\emailAdd{alfredo.glezcano@gmail.com}
\emailAdd{imtakjeon@gmail.com}

\abstract{We study rigid $\mathcal{N}=2$ supersymmetric theories on four-dimensional  manifolds with boundary. Starting from a family of algebraic boundary projectors, we construct the associated supersymmetric bulk-plus-boundary actions on a flat half-space and investigate the applicability of these projectors to curved backgrounds.  We show that these algebraic projectors are generally not compatible with the Killing spinor equations on curved backgrounds, even though particular Killing spinors may satisfy the boundary projection.   To overcome this limitation, we develop a construction of geometry-dependent, Killing-spinor-compatible projectors such that the projection of any bulk Killing spinor remains a solution of the Killing spinor equations. Using these projectors, we construct supersymmetric bulk-plus-boundary completions of the $\mathcal{N}=2$ chiral  density formula on a class of Euclidean Weyl multiplet backgrounds. Our examples include an $S^4$ cap, Euclidean $\mathrm{AdS}_4$, and Euclidean $\mathrm{AdS}_2 \times  S^2$, with boundaries at general latitudes or finite radial cutoffs. The resulting actions preserve off-shell supersymmetry without imposing boundary conditions on the fields.
}

\keywords{rigid supersymmetry, Euclidean supersymmetry, manifolds with boundary, Killing spinors, off-shell supersymmetry, superconformal tensor calculus, chiral density formulae}
\begin{document}
\maketitle

\section{Introduction}\label{sec:Introduction}
Supersymmetric theories on manifolds with boundaries are of particular interest in quantum field theory and gravity. Supersymmetry provides powerful tools for studying quantum effects, most notably through supersymmetric localization \cite{Pestun:2007rz}, which allows for exact computations of physical observables. Manifolds with boundaries naturally arise in various physical settings, including supersymmetric defects and interfaces \cite{Gaiotto:2008sd,Gaiotto:2008ak}, as well as holography. In particular, exact tests of holography \cite{Dabholkar:2010uh,Dabholkar:2011ec,Dabholkar:2014wpa,Jeon:2018kec,Iliesiu:2022kny} require supersymmetric computations in supergravity on manifolds with asymptotic boundaries. It is therefore important to properly formulate supersymmetric theories on manifolds with boundaries.

If a manifold has a boundary, it generally breaks part of the bulk supersymmetries as the supersymmetry algebra must not generate displacements normal to the boundary.  
Moreover, the supersymmetry variation of the bulk action is in general nonzero due to the boundary contribution,
\begin{equation}
    \delta_\varepsilon S_{\rm bulk}
    =
    \int_{\partial\mathcal M}
    {\rm d}^{d-1}x\,\sqrt h\,n_M V^M(\varepsilon).
    \label{IntroBulkVariation}
\end{equation}
For a proper formulation of supersymmetric theories
on manifolds with boundaries, it is thus essential to identify the preserved supersymmetries and to construct boundary actions that cancel the supersymmetry variations of the bulk actions.

The basic idea we follow is the extension of the standard tensor calculus to manifolds with boundaries. A simple example is  provided by the four-dimensional $\mathcal N=1$ chiral multiplet $(A, \psi, F)$, on the flat half-space. The usual $F$-density formula  is extended to the so-called ``$F+A$'' formula for a supersymmetric bulk-plus-boundary action~\cite{Belyaev:2007bg,Belyaev:2008ex,Belyaev:2008xk}
\begin{equation}
    S^F_{\rm bulk}+ S^A_{\rm bdry}    =
    \int_{\mathcal M}{\rm d}^{4}x\,\,F
    -
    \int_{\partial\mathcal M}{\rm d}^{3}x\,A\,.
    \label{IntroFA}
\end{equation}
Since $F$ varies into a total derivative, $\delta F = \bar{\varepsilon}\,\Gamma^M\partial_M \psi$, the variation of the bulk action gives rise to the boundary contribution, $\bar{\varepsilon}\,\Gamma_{\hat{n}}\psi$, which is canceled by the variation of the $A$-dependent boundary action, $-\bar{\varepsilon}\,\psi$, for the half of bulk supersymmetries satisfying the projection condition,
\begin{equation}\label{IntroProjector}
    \bar{\varepsilon}= \bar{\varepsilon}\,\Pi_+\,,\qquad \Pi_+ = \frac{1}{2}(1 +\Gamma_{\hat{n}})\,.
\end{equation}
An important feature of \eqref{IntroFA}  is that its supersymmetry does not require boundary conditions on the component fields, and  the cancellation takes place entirely off shell.  This is the principle of ``supersymmetry without boundary conditions.'' Consistent 
supersymmetric boundary conditions can then be derived from the variational principle \cite{vanNieuwenhuizen:2005kg,Belyaev:2010as}.

This idea has been studied from various perspectives. Belyaev and van Nieuwenhuizen developed a boundary tensor calculus for rigid supersymmetry and for three-dimensional $\mathcal N=1$ and four-dimensional $\mathcal N=1$ supergravities~\cite{Belyaev:2007bg,Belyaev:2008ex,Belyaev:2008xk}. Its application to  holographic renormalization was demonstrated in lower-dimensional supergravity models
in \cite{Grumiller:2009dx}. The same principle was further explored in terms of boundary actions and preserved supersymmetry subalgebras
\cite{DiPietro:2015zia}, and formulated using superforms and relative cohomology~\cite{Howe:2011tm}. A complementary geometric approach to four-dimensional $\mathcal N=1$ and $\mathcal N=2$ AdS supergravities with boundaries was developed in~\cite{Andrianopoli:2014aqa,Andrianopoli:2021rdk}. Supersymmetry projections and boundary conditions for $\mathcal N=2$ theories on curved three-manifolds were studied in \cite{Aprile:2016gvn}.
Four-dimensional $\mathcal{N}=1$ and $\mathcal N=2$ theories
on the flat half-space, hemispheres, and AdS backgrounds
have also been studied in
\cite{Gava:2016oep,herzog:2018lqz,Dedushenko:2018tgx,
KumarGupta:2019nay,Gupta:2020eev,Bason:2023bin,Bason:2025zpy}.

The goal of this paper is to extend the boundary tensor calculus in two directions: to four-dimensional $\mathcal N=2$ supersymmetry
and to curved backgrounds, following the principle of ``supersymmetry without boundary conditions.'' We achieve this by studying supersymmetry projectors and constructing the corresponding bulk-plus-boundary density formulae within the framework of superconformal tensor calculus.
A central role is played by the construction of
Killing-spinor-compatible projectors.
As a first step towards boundary tensor calculus for $\mathcal N=2$ supergravity, we restrict ourselves to rigid
supersymmetry by freezing the Weyl multiplet to a bosonic supersymmetric background
\cite{Festuccia:2011ws,Butter:2015tra}.
We work in Euclidean signature, where the symplectic-Majorana spinor notation is particularly convenient for implementing
boundary projections.
Our Euclidean $\mathcal N=2$ theory is obtained by Wick rotation of the Lorentzian theory.
The details and their relation to other formulations are discussed in Appendix~\ref{app:EuclieanN=2}.

A direct generalization of the conventional $\mathcal N=1$ projector in \eqref{IntroProjector} to $\mathcal N=2$ supersymmetry  was introduced in~\cite{herzog:2018lqz} and formulated in Euclidean signature in~\cite{KumarGupta:2019nay}.
It consists of a family of parameter-dependent
projectors, which we refer to as \emph{algebraic projectors}.
 Using these projectors, we first construct the chiral bulk-plus-boundary density formulae on flat half-space. A difficulty arises, however, when applying these projectors
to curved backgrounds: they are not generally compatible with the Killing-spinor equation and therefore cannot, in general, be used to select the preserved Killing spinors.  Nevertheless, with suitable choices of their parameters, a nontrivial subset of bulk Killing spinors can satisfy the algebraic boundary projection, even when the projectors are not compatible with the Killing spinor equations. We demonstrate this explicitly on the $S^4$ cap, Euclidean AdS$_4$ (EAdS$_4$), and
Euclidean AdS$_2\times S^2$.

To overcome this difficulty, we develop a general construction of projectors compatible with the Killing-spinor equation for a class
of both compact and non-compact backgrounds, which we refer to as \emph{Killing-spinor-compatible projectors}.  These projectors allow us to directly select the supersymmetries preserved by the boundary. Making use of their properties, we derive the corresponding supersymmetric bulk-plus-boundary density formulae. We explicitly demonstrate our construction on EAdS$_4$, the $S^4$ cap, and Euclidean AdS$_2\times S^2$ (EAdS$_2 \times S^2$). For the $S^4$ cap and EAdS$_4$, the resulting boundary
actions agree with the Weyl-covariant completion of
the flat-space expressions with the corresponding
algebraic projector parameters.
For EAdS$_2\times S^2$, an additional boundary term
involving the auxiliary tensor is required. The resulting bulk-plus-boundary density formulae are supersymmetric off shell without imposing boundary conditions on the component fields. They serve as building blocks for constructing supersymmetric actions
for vector multiplets on curved backgrounds with boundaries, and provide a framework for constructing boundary completions of
supergravity actions, at least in the bosonic sector, including
higher-derivative interactions.

The present work serves as a step towards a complete $\mathcal N=2$ tensor calculus on manifolds with boundaries. It also provides a starting point for investigating supersymmetric boundary conditions through the variational principle. On AdS backgrounds, compatibility between boundary conditions, normalizability, and supersymmetry
requires particular care~\cite{David:2019ocd,GonzalezLezcano:2023cuh,GonzalezLezcano:2023uar,GonzalezLezcano:2024rsi,Sen:2023dps}. We emphasize that our construction preserves supersymmetry at an arbitrary finite radial cutoff in AdS backgrounds. The resulting projectors and bulk-plus-boundary density
formulae may provide useful ingredients for supersymmetric holographic renormalization 
\cite{BenettiGenolini:2016tsn,Freedman:2016yue,An:2017ihs,Cabo-Bizet:2017xdr}, and thus for the supersymmetric localization and exact tests of holography. 

The paper is organized as follows.
In Section~\ref{AlgebraicP}, we construct the chiral bulk-plus-boundary density formula on the flat half-space
using the family of algebraic $\mathcal N=2$ projectors.  We then investigate the applicability of these projectors
to curved backgrounds.
In Section~\ref{sec:Compatible-projector}, we construct Killing-spinor-compatible projectors and study their properties.  In Section~\ref{sec:SUSYaction}, we derive the corresponding chiral bulk-plus-boundary density formulae and apply them to the $ S^4$ cap, EAdS$_4$, and EAdS$_2\times S^2$ backgrounds.  We conclude with a discussion in Section~\ref{sec:discussion}. Appendix~\ref{app:conventions} presents our conventions, and Appendix~\ref{app:curved-projectors} details the determination of the coordinate-dependent parameters of the algebraic projectors. Appendix~\ref{subsec:projector-properties} collects
useful algebraic identities for the Killing-spinor-compatible projectors. Appendix~\ref{app:EuclieanN=2} summarizes the Euclidean $\mathcal N=2$ chiral multiplet and its relation to the Lorentzian as well as alternative Euclidean formulations.

\section{Algebraic boundary projectors}\label{AlgebraicP}

We consider four-dimensional Euclidean $\mathcal N=2$
supersymmetry on a manifold $\mathcal M$ with a smooth
boundary $\partial\mathcal M$.
We use the index conventions summarized in
Appendix~\ref{app:conventions}:
$M=(\mu,n)$ for curved indices and $A=(a,\hat n)$
for local Lorentz indices.

Near the boundary, we choose a boundary-adapted
orthonormal frame in which the outward-pointing
unit normal satisfies
\begin{equation}
n^M e_M{}^A=\delta^A_{\hat n}.
\end{equation}
Accordingly,
\begin{equation}
n^M\Gamma_M=\Gamma_{\hat n},
\qquad
\mathcal D_{\hat n}\equiv n^M\mathcal D_M.
\end{equation}
These conventions do not require either the bulk
geometry or the boundary to be flat.

We first construct a family of boundary projectors from algebraic conditions on the supersymmetry parameters. We then use this family to construct an off-shell supersymmetric action on a flat half-space and examine its applicability the projectors to curved supersymmetric backgrounds.


\subsection{A family of 
algebraic projectors}\label{Flat-projector}

We review the construction of the family of
algebraic boundary projectors introduced in \cite{herzog:2018lqz,KumarGupta:2019nay}.
The supersymmetry algebra takes the schematic form
\begin{equation}
[\delta_1,\delta_2]
=
2\bar\varepsilon_{[2i}\Gamma^M
\varepsilon_{1]}^i\,\partial_M+\cdots,
\label{n=2FlatAlg}
\end{equation}
where the ellipsis denotes additional local
Lorentz, $R$-symmetry, and other gauge
transformations that may arise on a curved
background. The vector bilinear
\begin{equation}
\xi^M
=
2\bar\varepsilon_{[2i}\Gamma^M
\varepsilon_{1]}^i
\end{equation}
generates the diffeomorphism part of the algebra.
In the presence of a boundary, the preserved
supersymmetries must generate a vector tangent
to $\partial\mathcal M$, so that
\begin{equation}
\left.n_M\xi^M\right|_{\partial\mathcal M}=0.
\end{equation}

We select the preserved supersymmetry parameters
using complementary projectors $\Pi_\pm$,
satisfying
$\Pi_\pm^2=\Pi_\pm$ and
$\Pi_++\Pi_-=\mathbf 1$, such that
\begin{equation}
\begin{aligned}
\Pi_+{}^i{}_j\varepsilon^j=\varepsilon^i,\quad
\Pi_-{}^i{}_j\varepsilon^j=0,\qquad
\bar\varepsilon_j\overline\Pi_+{}^j{}_i
=\bar\varepsilon_i,\quad
\bar\varepsilon_j\overline\Pi_-{}^j{}_i
=0.
\end{aligned}
\label{ProjectionofKS}
\end{equation}
For the symplectic-Majorana conjugation
\begin{equation}
\bar\varepsilon_i
:=\epsilon_{ij}(\varepsilon^j)^T C,
\end{equation}
the conjugate projectors are defined by
\begin{equation}
\overline\Pi_\pm{}^j{}_i
=
-C^{-1}\epsilon^{jk}
(\Pi_\pm^T)_k{}^l\epsilon_{li}C.
\label{SMofProjector}
\end{equation}

To obtain a manifestly three-dimensional
boundary algebra, we impose the following
sufficient intertwining relations:
\begin{equation}
\begin{aligned}
\overline\Pi_\pm{}^i{}_j\Gamma_a
=\Gamma_a\Pi_\pm{}^i{}_j,\quad
\overline\Pi_\pm{}^i{}_j\Gamma_{\hat n}
=\Gamma_{\hat n}\Pi_\mp{}^i{}_j,
\quad
\Pi_\pm{}^i{}_j\Gamma_5
=\Gamma_5\Pi_\mp{}^i{}_j.
\end{aligned}
\label{ConditionofN=2Pr}
\end{equation}
The second relation ensures that the
supersymmetry bilinear has no normal
component. Indeed, for two preserved
parameters,
\begin{equation}
\begin{aligned}
\bar\varepsilon_{2i}
\Gamma_{\hat n}\varepsilon_1^i
&=
\bar\varepsilon_{2i}\overline\Pi_+{}^i{}_j
\Gamma_{\hat n}\Pi_+{}^j{}_k
\varepsilon_1^k
=
\bar\varepsilon_{2i}\Gamma_{\hat n}
\Pi_-{}^i{}_j\Pi_+{}^j{}_k
\varepsilon_1^k
=0,
\end{aligned}
\end{equation}
whereas the first relation retains the tangential components. The last relation follows from the
first two and the definition of $\Gamma_5$.
In particular, the vanishing of the normal
bilinear requires only the second relation.

Under the constant-coefficient ansatz and
the intertwining conditions
\eqref{SMofProjector}--\eqref{ConditionofN=2Pr},
one obtains the family
\cite{KumarGupta:2019nay}
\begin{align} \label{eq:ProjectorGeneric}
\begin{split}
\Pi_\pm{}^i{}_j
&=\frac12\left[
\delta^i{}_j
\pm \i(\vec v\cdot\vec\sigma)^i{}_j
\Gamma_5\Gamma_{\hat n}
e^{\alpha\Gamma_5}
\right],
\\
\overline\Pi_\pm{}^i{}_j
&=\frac12\left[
\delta^i{}_j
\pm \i(\vec v\cdot\vec\sigma)^i{}_j
\Gamma_5\Gamma_{\hat n}
e^{-\alpha\Gamma_5}
\right],
\end{split}
\end{align}
where $\vec v\in\mathbb R^3$ satisfies
$\vec v\cdot\vec v=1$,
$\vec\sigma=(\sigma_1,\sigma_2,\sigma_3)$,
and $\alpha$ is a complex parameter.

The $R$-symmetry transformations act on
these parameters: $SU(2)_R$ rotates $\vec v$,
while $SO(1,1)_R$ shifts
$\operatorname{Re}\alpha$.
For a flat background invariant under
constant $SU(2)_R\times SO(1,1)_R$
transformations, one may choose
$\vec v=(0,0,1)$ and
$\operatorname{Re}\alpha=0$, although we keep both parameters general below. 
The imaginary part of $\alpha$ specifies
the Euclidean conjugation condition
\begin{equation}
\bar\varepsilon_i
=
(\varepsilon^i)^\dagger
e^{-\i\,\operatorname{Im}(\alpha)\Gamma_5},
\label{KSreality}
\end{equation}
under which
\begin{equation}
\overline\Pi_\pm{}^i{}_j
=
e^{\i\,\operatorname{Im}(\alpha)\Gamma_5}
(\Pi_\pm{}^j{}_i)^\dagger
e^{-\i\,\operatorname{Im}(\alpha)\Gamma_5}.
\end{equation}

A useful consequence of
\eqref{eq:ProjectorGeneric} is
\begin{equation}
\overline\Pi_\pm{}^i{}_j
e^{\alpha\Gamma_5}\Gamma_{\hat n}\Gamma_5
=
\pm \i\,
\overline\Pi_\pm{}^i{}_k
(\vec v\cdot\vec\sigma)^k{}_j,
\label{eq:projectorID}
\end{equation}
which will be used to construct the
supersymmetric bulk-plus-boundary density.

For example, choosing
$\vec v=(0,0,1)$ and $\alpha=0$
gives
\begin{equation}
\Pi_\pm{}^i{}_j
=
\overline\Pi_\pm{}^i{}_j
=
\frac12\left(
\delta^i{}_j
\pm \i(\sigma_3)^i{}_j
\Gamma_5\Gamma_{\hat n}
\right),
\qquad
\Pi_\pm=\Pi_\pm^\dagger.
\label{eq:Projector1}
\end{equation}
In this case, \eqref{eq:projectorID}
reduces to
\begin{equation}
\overline\Pi_+{}^j{}_i
\Gamma_{\hat n}\Gamma_5
=
\i\,\overline\Pi_+{}^j{}_k
(\sigma_3)^k{}_i.
\label{eq:useful}
\end{equation}
Another useful choice is
$\vec v=(0,0,1)$ and $\alpha=\i\pi/2$,
for which
\begin{equation}
\begin{aligned}
\Pi_\pm{}^i{}_j
&=
\frac12\left(
\delta^i{}_j
\pm(\sigma_3)^i{}_j\Gamma_{\hat n}
\right),
\qquad
\overline\Pi_\pm{}^i{}_j
=
\frac12\left(
\delta^i{}_j
\mp(\sigma_3)^i{}_j\Gamma_{\hat n}
\right),
\end{aligned}
\label{ConstP_pi/2}
\end{equation}
satisfying
\begin{equation}
\overline\Pi_\pm{}^i{}_j
=
\Gamma_5(\Pi_\pm{}^j{}_i)^\dagger
\Gamma_5.
\end{equation}
The identity \eqref{eq:projectorID}
then becomes
\begin{equation}
\overline\Pi_\pm{}^i{}_j\Gamma_{\hat n}
=
\mp\overline\Pi_\pm{}^i{}_k
(\sigma_3)^k{}_j.
\end{equation}

The construction above is algebraic and
does not rely on a particular boundary
metric. The projector family can therefore
be defined locally on a curved manifold
using a boundary-adapted orthonormal frame.
Its compatibility with the Killing
spinors of a given supersymmetric
background is a separate question,
which we address in Section~\ref{Applicability}.


%
\subsection{
Chiral density formula on a flat half-space
}
We now specialize to the Euclidean half-space
\begin{equation}
\mathcal M
=
\bigl\{x\in\mathbb R^4\,\big|\,x^n\leq0\bigr\},
\qquad
ds^2=(dx^n)^2+
\delta_{\mu\nu}dx^\mu dx^\nu,
\qquad
\partial\mathcal M=\{x^n=0\}.
\label{EuclideanHalf}
\end{equation}
The coordinate $x^n$ is oriented so
that its positive direction points outward.

We take the bosonic Weyl-multiplet
background to be trivial. In particular,
the auxiliary tensor, and the $SU(2)_R$ and $SO(1,1)_R$
$R$-symmetry connections vanish,
\begin{equation}
T_{AB}=0,
\qquad
\mathcal{V}_M{}^i{}_j=0,
\qquad
A_M^{(R)}=0.
\end{equation}
The rigid Killing spinors are therefore
constant,
\begin{equation}
\partial_M\varepsilon^i=0.
\end{equation}
We also take the projector parameters $\vec v$ and $\alpha$ to be constant.

We apply the projector
\eqref{eq:ProjectorGeneric}
to find the $\mathcal{N}=2$ supersymmetric bulk-boundary action on this flat half-space, which is analogous to the $F+A$ density formula of the $\mathcal{N}=1$ theory reviewed in Section \ref{sec:Introduction}.
We consider the Euclidean chiral and anti-chiral multiplet denoted by $\pm$ with Weyl weight $w=2$,
\begin{equation}
    ( A_\pm\,, \Psi^i_\pm\,, B^{ij}_\pm\,, F^{\mp}_{AB}\,, \Lambda^i_\pm\,, \cC_\pm )\,.
\end{equation} 
See Appendix \ref{app:EuclieanN=2} for a detailed review that includes supersymmetry transformation rules and the relation to the multiplet of Lorentzian theory. The bulk Lagrangian density is presented in \eqref{BulkChiralDensity}. Setting gravitino zero and for any constant 
 $\vec v$ and $\alpha$,
we obtain the supersymmetric bulk-plus-boundary action on the flat half-space 
\begin{align}
S_{\mathrm{total}}^{(\pm)}
&=
S_{\mathrm{bulk}}^{(\pm)}
+S^{(\pm)B}_{\mathrm{bdry}}
+S^{(\pm)A}_{\mathrm{bdry}},
\nonumber\\
S^{(\pm)}_{\mathrm{bulk}}
&=
\frac12\int_{\mathcal M}{\rm d}^4x\,
(\mathcal{C}_+ \pm \mathcal{C}_-),
\nonumber\\
S^{(\pm)B}_{\mathrm{bdry}}
&=
-\frac12\int_{\partial\mathcal M}d^3x\,
\vec v\cdot(\sigma_2\vec\sigma)_{ij}
\left(
e^\alpha B_+
\pm e^{-\alpha}B_-
\right)^{ij},
\nonumber\\
S^{(\pm)A}_{\mathrm{bdry}}
&=
\int_{\partial\mathcal M}d^3x\,
\left(
e^{2\alpha}\partial_{\hat n} A_+
\pm e^{-2\alpha} \partial_{\hat n} A_-
\right).
\label{totalAction}
\end{align}
Since there are two independent chiral multiplets, we have two actions $S^{(\pm)}_{\rm total}$. One includes the ordinary kinetic terms, and the other includes topological terms. The parameters $\vec{v}$ and $\alpha$ may have simple choices. For example, for $\vec v=(0,0,1)$ and $\alpha=0$,
the action takes the form 
\begin{equation}
\begin{aligned}
S^{(\pm)}_{\mathrm{total}}
={}&
\frac12\int_{\mathcal M}{\rm d}^4x\,
(\mathcal{C}_+ \pm \mathcal{C}_-)
+
\int_{\partial\mathcal M}d^3x
\left[
-\frac{\i}{2}(\sigma_1)_{ij}
(B_+ \pm B_-)^{ij}
+\partial_{\hat n}(A_+ \pm A_-)
\right]\,,
\end{aligned}
\label{totalAction1}
\end{equation}
and for $\vec v=(0,0,1)$ and
$\alpha=\i\pi/2$, the action reads
\cite{Bason:2023bin}
\footnote{
We consider conformally invariant
actions with Weyl weight $w=2$.
The general case $w\neq2$ is
discussed in \cite{Bason:2023bin},
in particular in Eqs.~(3.2) and (3.4).
}
\begin{equation}
\begin{aligned}
S^{(\pm)}_{\mathrm{total}}
={}&
\frac12\int_{\mathcal M}{\rm d}^4x\,
(\mathcal{C}_+ \pm \mathcal{C}_-)
+
\int_{\partial\mathcal M}d^3x
\left[
\frac12(\sigma_1)_{ij}
(B_+ \mp B_-)^{ij}
-\partial_{\hat n}(A_+ \pm A_-)
\right].
\end{aligned}
\label{totalAction2}
\end{equation}

Let us verify the supersymmetry
invariance of \eqref{totalAction}
under the transformations selected
by \eqref{ProjectionofKS}. For the bulk action $S^{(+)}_{\rm bulk}$, 
 the  variation is
\begin{equation}
\delta S^{(+)}_{\mathrm{bulk}}
=
-\int_{\partial\mathcal M}d^3x\,
\bar\varepsilon_i
\Gamma_{\hat n}\Lambda^i.
\label{eq:deltaSbulk_Flat}
\end{equation}
where the normal direction is fixed as outward.

Using the property of the projector \eqref{eq:projectorID}, and integration by parts along the boundary,
the variation of the $B$-type boundary
term becomes
\begin{align}
\delta S^{(+)B}_{\mathrm{bdry}}
={}&\int_{\partial\mathcal M}d^3x
\left[
\i\,\bar\varepsilon_j
(\vec v\cdot\vec\sigma)^j{}_i
e^{\alpha\Gamma_5}\Gamma_5\Lambda^i
   +\i\,\bar\varepsilon_j
(\vec v\cdot\vec\sigma)^j{}_i
\Gamma^M e^{\alpha\Gamma_5}
\partial_M\Psi^i
 \right]\nonumber
 \\
 ={}&
\int_{\partial\mathcal M}d^3x
\left[
\bar\varepsilon_i
\Gamma^{\hat n}\Lambda^i
-
\bar\varepsilon_i\Gamma_5
e^{2\alpha\Gamma_5}
\partial_{\hat n}\Psi^i
\right],
\end{align}
where we have dropped the tangential total derivative, using the constancy of $\varepsilon$, $\vec v$, and $\alpha$ along the boundary.
The first term cancels
\eqref{eq:deltaSbulk_Flat}.
The remaining term is canceled by
the variation of the $A$-type
boundary contribution,
\begin{align}
\delta S^{(+)A}_{\mathrm{bdry}}
={}&
\int_{\partial\mathcal M}d^3x\,
\left[
e^{2\alpha}\bar\varepsilon_{i+}\partial_{\hat n}\Psi_+^i
-
e^{-2\alpha}\bar\varepsilon_{i-}\partial_{\hat n}\Psi_-^i
\right]
\nonumber\\
={}&
\int_{\partial\mathcal M}d^3x\,\,
\bar\varepsilon_i\Gamma_5
e^{2\alpha\Gamma_5}\partial_{\hat n}\Psi^i\,.
\end{align}
Consequently,
\begin{equation}
\delta S^{(+)}_{\mathrm{total}}=0,
\end{equation}
without imposing boundary conditions
on the chiral-multiplet fields. Similarly, the verification of supersymmetry invariance of $ \delta S^{(-)}_{\rm total}=0$ is straightforward. The main difference from the previous process is that we will have additional $\Gamma_5$  insertions preceding some of the $\Lambda^i$ and $\Psi^i$ in the fermion bilinears appearing in the variation of the bulk action.

\subsection{Applicability to curved supersymmetric backgrounds
}\label{Applicability}

We now examine the applicability of
the algebraic boundary projector
\eqref{eq:ProjectorGeneric}
to curved supersymmetric backgrounds.

In a neighborhood of a smooth boundary,
we can introduce Gaussian normal
coordinates such that
\begin{equation}
\partial\mathcal M=\{x^n=0\},
\qquad
ds^2=(dx^n)^2+
h_{\mu\nu}(x^n,x)\,dx^\mu dx^\nu.
\end{equation}
Unlike the Euclidean half space \eqref{EuclideanHalf}, the induced metric $h_{\mu\nu}$ may have nontrivial intrinsic curvature, and 
its normal derivative determines the
extrinsic curvature
\begin{equation}
K_{\mu\nu}
=
\frac12\partial_n h_{\mu\nu}
\big|_{x^n=0}.
\end{equation}

In this boundary adapted orthonormal frame, the algebraic projector relations
of Section~\ref{Flat-projector}
remain well-defined locally. However,  to ensure that the projection of any bulk Killing spinor continues to satisfy the tangential Killing spinor equations, we need to require an additional compatibility condition.  Consider the bulk Killing spinor equation \begin{equation}\label{KS_connection}
\mathbb D_M\varepsilon^i=0,
\end{equation}
where $\mathbb D_M$ denotes the
Killing spinor connection, including
the spin and $R$-symmetry
connections and algebraic couplings to the background fields. We require compatibility with the tangential Killing spinor equations in the sense of the operator identity
\begin{equation}
[\mathbb D_\mu,\Pi_+]=0\,,
\label{eq:projectorcompatible}
\end{equation}
along the tangential direction to the boundary. This ensures that the projection of any bulk Killing spinor satisfies the tangential Killing spinor equations on the boundary. 

\subsubsection{Failure of tangential compatibility} 

For the algebraic projector family \eqref{eq:ProjectorGeneric}, we allow
both $\vec v$ and $\alpha$ to depend on the coordinates. The mixed spin
connection is fixed by the extrinsic curvature,
$-\omega_a{}^{b\hat n}=K_a{}^b$, and this is what generates the
extrinsic-curvature piece of \eqref{eq:projectorcompatible},
\begin{equation}
\frac12 K_a{}^b
[\Gamma_{b\hat n},\Pi_+]
=
\frac{\i}{2}K_a{}^b
(\vec v\cdot\vec\sigma)
(\cosh\alpha\,\Gamma_5-\sinh\alpha)
\Gamma_b\,.
\end{equation}
No other term in $[\mathbb D_\mu,\Pi_+]$ can cancel this piece: the
parameter-derivative and $SU(2)_R\times SO(1,1)_R$ terms sit in the normal
directions $\Gamma_{\hat n},\Gamma_5\Gamma_{\hat n}$, never the tangential
$\Gamma_b$ above; and the remaining algebraic couplings, being Clifford-odd,
give Clifford-even commutators with $\Pi_+$, unlike the Clifford-odd term
above.

Tangential compatibility therefore requires
\begin{equation}
K_a{}^b(\vec v\cdot\vec\sigma)
(\cosh\alpha\,\Gamma_5-\sinh\alpha)
\Gamma_b=0.
\end{equation}
Since $(\vec v\cdot\vec\sigma)^2=1$, and
\begin{equation}
\cosh\alpha\,\Gamma_5-\sinh\alpha
=\Gamma_5e^{-\alpha\Gamma_5}
\end{equation}
is invertible, this forces $K_a{}^b=0$.
Nonvanishing extrinsic curvature therefore obstructs tangential compatibility for the entire family of algebraic projectors.
This motivates the Killing-spinor-compatible
projectors constructed in Section~\ref{sec:Compatible-projector}.

A manifestation of this obstruction can be seen
in the asymptotic behavior of AdS Killing spinors.
With standard AdS asymptotics, a bulk Killing spinor decomposes as
\begin{equation}
    \ve(\rho,x)
    \sim
    e^{\rho/2}\ve_+(x)+e^{-\rho/2}\ve_-(x),
    \qquad
    \Pi_\pm\ve_\pm(x)=\ve_\pm(x),
\end{equation}
with $\rho$ the dimensionless radial coordinate and $\Pi_\pm$ the constant
projectors of \eqref{eq:Projector1} or \eqref{ConstP_pi/2}, depending on
convention. These separate the leading and subleading components, but the
two components do not, in general, separately satisfy the tangential
Killing spinor equation.

\subsubsection{
Applicability beyond Killing-spinor compatibility}\label{sec:applicability}
Even when the tangential compatibility condition
\eqref{eq:projectorcompatible} fails, there may exist bulk Killing spinors satisfying the boundary projection condition. Namely, we seek spinors satisfying
\begin{equation}
    \mathbb D_M\varepsilon=0,
    \qquad
    \left.\Pi_+\varepsilon\right|_{\partial\mathcal M}
    =
    \left.\varepsilon\right|_{\partial\mathcal M}.
    \label{eq:particularKSprojection}
\end{equation}
We demonstrate this possibility on the following three
backgrounds, with explicit Killing spinor solutions
given in Appendix~\ref{app:curved-projectors}.

\subsubsection*{$\textit{S}^4$ cap}

Consider an $S^{\,4}$ cap bounded by a latitude $\theta=\theta_0$, with metric
\begin{equation}
ds^2=L^2\left(
d\theta^2+\sin^2\theta\,d\Omega_{S^3}^2
\right).
\end{equation}
The extrinsic curvature is
\begin{equation}
K_a{}^b
=\frac{\cot\theta_0}{L}\delta_a{}^b,
\end{equation}
so the tangential compatibility condition fails at a generic latitude.
Nevertheless, half of the bulk Killing spinors satisfy the boundary projection condition~\eqref{eq:particularKSprojection} for
\begin{equation}\label{eq:Algebraic_parameterS4}
    \vec v=(0,0,1),
    \qquad
    \alpha=\operatorname{arcsinh}(\cot\theta_0)
    +\frac{\i\pi}{2}.
\end{equation}
The Killing spinors satisfying this boundary projection are those associated with negative-chirality constant spinors ($\Gamma_5\varepsilon_0=-\varepsilon_0$) in the explicit solutions given in Appendix~\ref{app:S4-projector}.
 At the equator $\theta_0=\pi/2$, the projector reduces to $\Pi_+=\frac12(1+\sigma_3\Gamma_{\hat n})$,
which also satisfies the tangential compatibility condition.  This is consistent with the use of constant algebraic projectors in previous studies of supersymmetric theories on the hemisphere
\cite{KumarGupta:2019nay,Gupta:2020eev,Bason:2023bin}.

\subsubsection*{EAdS$_4$}

The same mechanism applies to EAdS$_4$ ($\mathbb{H}^4$).
In global coordinates, the metric is
\begin{equation}
    ds^2=L^2\left(
    d\rho^2+\sinh^2\rho\,d\Omega_{S^3}^2
    \right).
\end{equation}
The extrinsic curvature of a radial hypersurface
$\rho=\rho_0$ is
\begin{equation}
    K_a{}^b
    =\frac{\coth\rho_0}{L}\delta_a{}^b.
\end{equation}
Despite the failure of tangential compatibility, half of the bulk Killing spinors satisfy the
 boundary projection condition~\eqref{eq:particularKSprojection} for
\begin{equation}\label{eq:Algebraic_parameterH4}
    \vec v=(0,0,1),
    \qquad
    \alpha=\log\coth\frac{\rho_0}{2}.
\end{equation}
The Killing spinors satisfying this boundary projection are those associated with negative-chirality constant spinors ($\Gamma_5\varepsilon_0=-\varepsilon_0$) in the explicit solutions given in Appendix~\ref{app:H4-projector}.
 In Poincar\'e coordinates, half of the bulk Killing spinors satisfy the algebraic boundary projection with constant parameters $\vec v=(0,0,1)$ and $\alpha=0$. Unlike the equatorial boundary of the $S^4$ hemisphere,
the extrinsic curvature remains nonvanishing, and hence the tangential compatibility condition is not
satisfied. Nevertheless, constant algebraic projectors can be used in AdS backgrounds, as exemplified by the construction of supersymmetric holographic counterterms in lower-dimensional supergravity
\cite{Grumiller:2009dx}.

\subsubsection*{EAdS$_2\times \textit{S}^2$}

Consider EAdS$_2\times S^2$ ($\mathbb{H}^2\times S^2$)
with metric
\begin{equation}    ds^2=L^2\left(d\rho^2+\sinh^2\rho\,d\tau^2\right)   +L^2\left(d\vartheta^2+\sin^2\vartheta\,d\varphi^2\right).
    \label{eq:ads2s2metric0}
\end{equation}
The only nonvanishing component of the extrinsic curvature at $\rho=\rho_0$ is
\begin{equation}
    K_{\hat\tau}{}^{\hat\tau}
    =\frac{\coth\rho_0}{L}.
\end{equation}
As in the EAdS$_4$ case, the nonvanishing extrinsic curvature obstructs tangential compatibility.

Unlike the previous two backgrounds, no choice of parameters in the algebraic projector family allows half of the bulk Killing spinors to satisfy the boundary projection condition~\eqref{eq:particularKSprojection} at a finite radial cutoff, even when $\alpha$ and $\vec v$ are allowed to depend on the coordinates, as shown in Appendix~\ref{app:H2S2-projector}. 
Nevertheless, particular bulk Killing spinors can satisfy the algebraic boundary projection with projector parameters that vary along the boundary. In global coordinates, we find
\begin{equation}
    \tanh\alpha=\frac{\cos\vartheta}{\cosh\rho_0},
    \label{eq:tanhAlpha}
\end{equation}
 with the corresponding $\vec v$ given in
\eqref{app:H2S2-v}. This choice exhibits at least one of the eight real bulk supercharges, corresponding to the explicit Killing spinor solutions given in~\ref{app:H2S2-projector}.

These examples demonstrate that nontrivial subspaces of bulk Killing spinors can satisfy the algebraic boundary projection condition even when tangential compatibility fails. In this case, since applying
the algebraic projection operator to a generic bulk Killing spinor does not necessarily yield another Killing spinor, the preserved Killing spinors must
be found by solving the bulk Killing spinor equations together with the boundary projection condition, rather than by projecting arbitrary bulk Killing spinors.

Having identified bulk Killing spinors satisfying the algebraic boundary projection, it is natural to ask whether the boundary actions constructed in
\eqref{totalAction} can be extended to curved backgrounds. As we will show in Section~\ref{sec:comparison-algebraic},  for the $S^4$ cap and EAdS$_4$, where the auxiliary tensor $T_{AB}$ vanishes, the corresponding
supersymmetric boundary actions can be obtained from
\eqref{totalAction} by introducing the induced volume
element and the Weyl-covariant normal derivative. For EAdS$_2\times S^2$, however, the nonvanishing auxiliary tensor $T_{AB}$ requires further boundary terms. 

\section{
Killing-spinor-compatible projectors
}\label{sec:Compatible-projector}

In this section,  we construct  projectors defined as
\begin{equation}\label{eq:defProjector}
    \Pi_\pm^2 = \Pi_\pm \,, \qquad \Pi_+ + \Pi_- =\mathrm{1}\,,
\end{equation}
that are compatible with the Killing spinor equations on curved backgrounds satisfying
\begin{equation}\label{KS-compatibility}
[\mathbb D_M,\Pi_+]=0\,.
\end{equation}
We require the compatibility in both the tangential and normal directions to consistently define the projector at any choice of boundary slice, i.e. to define the projector obtained via
normal transport. Such a projector maps any bulk Killing spinor to another solution of the
Killing spinor equation.

To pursue this
construction, we relax the algebraic
intertwining conditions
\eqref{ConditionofN=2Pr}, retaining only
\begin{equation}\label{NoramlCondition}
\overline\Pi_\pm\Gamma_{\hat n}
=\Gamma_{\hat n}\Pi_\mp\,,
\end{equation}
to ensure that the normal directional translation symmetry is broken.

\subsection{Assumptions on the backgrounds}
We assume that the boundary of the space is homogeneous and the neighborhood of the boundary admits a cohomogeneity-one foliation by homogeneous hypersurfaces, 
\begin{equation}
    \mathcal M\simeq I_{x^n}\times\Sigma_{x^n},
\qquad
ds^2=L^2(dx^{n})^2+h_{\mu\nu}(x^n,x)dx^\mu dx^\nu\,,
\end{equation}
and that $R$-symmetry gauge fields and auxiliary fields preserve the isometry on each hypersurface. 

We further restrict to backgrounds for which the $\mathcal N=2$ Killing-spinor equation  can be written near the boundary as
\begin{equation}\label{KillingGeneral}
0= \mathbb D_M \varepsilon^i \equiv
 D_M\varepsilon^i
 -
 \frac{1}{2L}\mathcal A^i{}_j\Gamma_M\varepsilon^j,
\end{equation}
where $\mathcal A^i{}_j$ acts on both spinor and $SU(2)_R$ indices and is Clifford-even,
\begin{equation}\label{AG5commute}
     [\mathcal A^i{}_{j},\Gamma_5]=0\,.
\end{equation}
We assume that $\mathcal A$ is constant in a radially
parallel orthonormal frame and in the radial gauge for the
$R$-symmetry connections.  In particular,
\begin{equation}
\partial_n\mathcal A=0 .
\end{equation}
The flux contribution
$T_{AB}\Gamma^{AB}\Gamma_M\varepsilon^i$ in the generic $\cN =2$ Killing spinor equation \eqref{MainKilling}
automatically belongs to this class. For the contribution involving the
$S$-supersymmetry parameter, originally given as $\Gamma_5\Gamma_M\eta^i$, this restriction requires $\eta^i$ to be algebraically related to $\varepsilon^i$ in a manner compatible with the factorized equation above \eqref{KillingGeneral}.

In the backgrounds considered in this paper, the $SU(2)_R$ structure of $\mathcal A^i{}_j$ is taken to be either $\delta^i{}_j$ or $(\sigma_3)^i{}_j$. In  the latter case, the triplet direction has been chosen to be $\sigma_3$ by an $SU(2)_R$ rotation. The relevant examples are
\begin{equation}
\begin{aligned}\label{examples_A}
\mathcal A^i{}_j
&=(\sigma_3)^i{}_j\Gamma_5,
&&\mbox{for } S^4\text{ cap}\,,
\\
\mathcal A^i{}_j
&=\i(\sigma_3)^i{}_j\Gamma_5,
&&\mbox{for } {\rm EAdS}_4,\\
\mathcal A^i{}_j
&=-\delta^i{}_j\Gamma_{\hat{n}\hat{\tau}},\quad
&&\mbox{for } {\rm EAdS}_2\times S^2\,.
\end{aligned}
\end{equation}
where $\hat n$ and $\hat\tau$ denote the local
radial and angular directions of the EAdS$_2$ factor, respectively.
Note that the backgrounds considered fall into  two classes according to the radial generator $\cA \Gamma_{\hat{n}}$:
\begin{align}
\label{CompactAG}
    &(\cA \Gamma_{\hat{n}})^2 =-1\,,\qquad \mbox{Sphere/ compact type}\\
\label{NoncompactAG}
     &(\cA \Gamma_{\hat{n}})^2 =1\,,\qquad \mbox{  AdS/ hyperbolic type}\,.
\end{align}
\subsection{Projector construction} \label{sec:EVKillingSpinorsP}
In this section, we use the normal directional compatibility of \eqref{KS-compatibility} and the algebraic condition \eqref{NoramlCondition} to 
construct the Killing-spinor-compatible projectors. 

For the projectors, we further require to preserve the reality condition 
\begin{equation}
    \overline\Pi_\pm
    =
    e^{\i\beta\Gamma_5}
    \Pi_\pm^\dagger
    e^{-\i\beta\Gamma_5},\qquad \mbox{for some }\beta \in \mathbb{R}\,,
    \label{eq:projector-reality}
\end{equation}
to preserve the reality condition of the Killing spinor with adopted $\beta$,
\begin{equation}\label{eq:KSrealtiybeta}
    \bar{\varepsilon} = \varepsilon^\dagger e^{-\i \beta \Gamma_5}\,.
\end{equation}
We also want to preserve the projected Killing spinor under the isometry generator $\xi$ of the boundary hypersurface, so require
\begin{equation}
    [\mathcal L_\xi^{\rm spin},\Pi_\pm]=0,
    \label{eq:projector-isometry}
\end{equation}
 with a compensating $R$-symmetry transformation included whenever required, where $\cal{L}_\xi^{\rm spin}$ is spin Lie derivative.

\subsubsection{Normal transport}
We start with the normal directional compatibility. We choose an orthonormal frame aligned with the foliation together with the radial gauge for the $R$-symmetry connections so that
\begin{equation}
\omega_n{}^{AB}=0,
\qquad
\mathcal{V}_n{}^i{}_j=0,
\qquad
A_n^{(R)}=0\,.
\end{equation}
Then the normal direction of the Killing-spinor equation \eqref{KillingGeneral} becomes 
\begin{equation}
\partial_{n}\varepsilon^i
=
\frac12 {\mathcal A^i{}_j}\Gamma_{\hat{n}}\varepsilon^j,
\label{RadialKSE}
\end{equation}
 Its solution is
\begin{equation}\label{transportingKS}
\varepsilon(x^n,x^\mu)
=
U(x^n)\varepsilon(x^\mu),
\qquad
U(x^n)
=
e^{\frac12 x^n\mathcal A \Gamma_{\hat{n}}}\,,
\end{equation}
where $\varepsilon(x^\mu)$  depends only on the tangential direction along the boundary and is defined to absorb the integration constant of $x^n$.

Accordingly, the normal component of the compatibility \eqref{KS-compatibility} with the form of Killing spinor equation \eqref{KillingGeneral}, 
\begin{equation}
[\mathbb{D}_n, \Pi_{\pm}]= 
\partial_n\Pi_\pm
-
\frac{1}{2}
[\mathcal A\Gamma_{\hat{n}},\Pi_\pm]
=
0 \,,
\label{eq}
\end{equation}
is solved by 
\begin{equation}
\Pi_\pm(x^n)
=
U(x^n)\mathring{\Pi}_\pm 
U^{-1}(x^n).
\label{GeneralRadialProjector}
\end{equation}
where $\mathring{\Pi}_\pm$ is an $x^n$-independent ``seed'' projector 
\begin{equation}\label{ConstantP}
    {\mathring{\Pi}_{\pm}}^i{}_{j} = \frac{1}{2}(\delta^i_j \pm H^{i}{}_{j})\,, \qquad {H}^i{}_{k}H^k{}_j = \delta^i_{j}\,.
\end{equation}
In general, $H$ may depend on the tangential coordinates.
For the homogeneous backgrounds considered in this paper,
we restrict ourselves to constant $H$ in the chosen frame.

We consider two simple classes of seed projectors, depending on their relation to the generator of normal transport, $\mathcal A\Gamma_{\hat n}$.
The commuting class $[{\mathcal A}\Gamma_{\hat{n}},H]=0$ gives normal-coordinate-independent projectors, whereas the anticommuting class $\{{\mathcal A}\Gamma_{\hat{n}},H \}=0$ gives nontrivially transported projectors.

\subsubsection{
Normal-coordinate-independent projectors}
In the case of commuting branch \begin{equation}
    [{\mathcal A}\Gamma_{\hat{n}},H]=0 \label{HcommutationAG}
\end{equation}
the projector \eqref{GeneralRadialProjector} becomes normal coordinate-independent, and  we can write the projector and its conjugate as
\begin{equation}
    {\Pi}_{\pm}^i{}_{j}= \frac{1}{2}\left( \delta^i_j \pm H^i{}_{j}\right)\,,\qquad {\overline{\Pi}_{\pm}}^i{}_{j}= \frac{1}{2}\left( \delta^i_j \pm \overline{H}^i{}_{j}\right)\,,\qquad \overline{H}^i{}_{j}:= -C^{-1} \epsilon^{ik} {H^T}_{k}{}^{l}\epsilon_{lj}C\,.
\end{equation}

In this subsection, we will show the limitation of this commuting branch. To this end, we shall consider  backgrounds with the following additional properties:
%
\begin{enumerate}
    \item The homogeneous hypersurfaces are Riemannian symmetric spaces with vanishing $R$-symmetry connections.

    \item The dimensionless principal curvatures $k_a$, defined by diagonalizing the extrinsic curvature, $K_{a}{}^{b}=L^{-1}k_a \delta_a^b$,
    satisfy
    \begin{equation}\label{eq:extrinsic-nondegeneracy}
         k_a^2 \neq s \qquad \text{for all } a,
        \qquad
        (\mathcal A\Gamma_{\hat n})^2=s\,\mathrm{1},
        \quad s=\pm1.
    \end{equation}
\end{enumerate}
These properties hold on all regular finite normal
slices of the three explicit backgrounds
in~\eqref{examples_A}, with the metrics given in
Section~\ref{sec:applicability}.%
\footnote{The Poincar\'e patches of EAdS$_4$ and
EAdS$_2\times S^2$ considered in
Appendix~\ref{app:curved-projectors} are not covered by the following argument, since the condition~\eqref{eq:extrinsic-nondegeneracy} is not satisfied.}

The isometry condition \eqref{eq:projector-isometry} for the commuting branch reads
\begin{equation}
    0=[\mathcal L_\xi^{\rm spin},H]
    =
    \xi^\mu D_\mu^{(\Sigma)}H
    +\frac14
    (\nabla_a^{(\Sigma)}\xi_b)
    [\Gamma^{ab},H],
\end{equation}
where $D_\mu^{(\Sigma)}$ and $\nabla_a^{(\Sigma)}$
denote the intrinsic spinorial and Levi-Civita
covariant derivatives on the hypersurface
$\Sigma_{x^n}$, respectively.
 At any point of a three-dimensional Riemannian symmetric space, there exist three infinitesimal transvection generators whose values span the tangent space and whose covariant derivatives vanish at that point.
 Hence,

\begin{equation}\label{eq:intrinsic-H}
    D_\mu^{(\Sigma)}H=0.
\end{equation}

The tangential compatibility condition
\eqref{KS-compatibility} then reduces to

\begin{equation}
    \left[
        \omega_\mu{}^{a\hat n}\Gamma_{a\hat n}
        +\frac1L\mathcal A\Gamma_\mu,H
    \right]=0.
\end{equation}
Using $\omega_a{}^{b\hat n}=-K_a{}^b$ and
$\mathcal A\Gamma_a =-\mathcal A\Gamma_{\hat n}\Gamma_{a\hat n}$, together with \eqref{HcommutationAG}, we obtain
\begin{equation}
    (k_a+\mathcal A\Gamma_{\hat n})
    [\Gamma_{a\hat n},H]=0
    \qquad \text{(no sum over $a$)}
\end{equation}
in a frame diagonalizing the extrinsic curvature. Multiplying from the left by
$(k_a-\mathcal A\Gamma_{\hat n})$ gives
\begin{equation}
    (k_a^2-s)[\Gamma_{a\hat n},H]=0.
\end{equation}
By \eqref{eq:extrinsic-nondegeneracy},
$[\Gamma_{a\hat n},H]=0$ for all tangential directions,
which further implies $[\Gamma_{AB},H]=0$.
Thus, the most general form of $H$ is
\begin{equation}
    H=M_0+M_5\Gamma_5,
\end{equation}
where $M_0$ and $M_5$ act on the $SU(2)_R$ indices.

The normal intertwining condition \eqref{NoramlCondition}
implies
\begin{equation}
    \overline M_0=-M_0,\qquad
    \overline M_5=M_5,
\end{equation}
so that $M_0$ and $M_5$ are an $SU(2)_R$ triplet
and singlet, respectively.
Since $[H,\Gamma_5]=0$, the reality condition
\eqref{eq:projector-reality} reduces to
$\overline H=H^\dagger$, yielding
\begin{equation}
    H=\i\vec u\cdot\vec\sigma+m\Gamma_5,
    \qquad \vec u\in\mathbb R^3,\quad m\in\mathbb R.
\end{equation}
The condition $H^2=1$ then gives
\begin{equation}
    m^2-\vec u\cdot\vec u=1,\qquad m\vec u=0,
\end{equation}
whose only solutions are $H=\pm\Gamma_5$.
However, by \eqref{AG5commute}, $\Gamma_5$
anticommutes with $\mathcal A\Gamma_{\hat n}$,
in contradiction with \eqref{HcommutationAG}.

We thus conclude that, for the class of backgrounds
specified above, there is no normal-coordinate-independent
projector satisfying the required algebraic, Killing-spinor
compatibility, isometry, and reality conditions.
\subsubsection{
Nontrivially transported projectors}  
We now turn to the anticommuting class of seed projectors, which provides a simple realization of nontrivial normal transport. The condition for $H$ is summarized as
\begin{eqnarray}\label{Assumption_Anticom}
    &&  \{H\,, \cA \Gamma_{\hat{n}} \}^i{}_{j}=0\,,
        \\
        \label{Assumption_H2=1}
       && H^{i}{}_{k} H^k{}_j=\delta^i_j\,, 
         \\
         \label{Assumption_eta-indep}
       && \partial_n H^i{}_{j} =0\,.
\end{eqnarray}
The general solution \eqref{GeneralRadialProjector}
then reduces to
\begin{equation}\label{PAnsatz}
    {\Pi_{\pm}}^i{}_{j}= \frac{1}{2}\left( 1 \pm \exp ({\cA \Gamma_{\hat{n}}\,x^n})\,H \right)^i{}_{j}\,, \qquad 
    {\overline{\Pi}_{\pm}}^i{}_{j}=\frac{1}{2}\left( 1 \pm \overline{H}\,{\exp (\overline{\cA \Gamma_{\hat{n}}}\,x^n)} \right)^i{}_{j}\,.
   \end{equation}
The anticommutation condition \eqref{Assumption_Anticom}
implies 
\begin{equation}
    (\Pi_{\pm} \cA \Gamma_{\hat{n}})^i{}_{j} = (\cA \Gamma_{\hat{n}}\Pi_{\mp})^i{}_{j}\,.
\end{equation} 
Since $\mathcal A\Gamma_{\hat n}$ is invertible,
the two projected sectors have equal rank.

Due to the property \eqref{Assumption_H2=1}, the matrix $H$ splits the  3-dimensional part of the spinor of \eqref{transportingKS} into two sectors as
\begin{equation}
    H^i{}_{j} \ve(x^\mu)^j_\pm = \pm \ve(x^\mu)^i_\pm\,,
\end{equation}
so that the $ {\Pi_{\pm}}^i{}_{j}$ defined in \eqref{PAnsatz} splits the Killing spinor solutions into two sectors of equal rank.
From the following, let us assume the $SU(2)_R$ part of $H^i{}_j$ is either
\begin{equation}
    H^i{}_{j} \sim \delta^i_j \; \mbox{    or     }\; {\sigma_3}^i{}_{j}\,.
\end{equation}

 Now, demanding the normal directional intertwining condition \eqref{NoramlCondition},  upon the ansatz of the projector \eqref{PAnsatz},  is equivalent to
\begin{equation}\label{n-projection2}
    \overline{H}\, \exp\bigl({\overline{\cA \Gamma_{\hat{n}}}\,x^n}\bigr)\,\Gamma_{\hat{n}} \exp({\cA \Gamma_{\hat{n}}\,x^n})=  - \Gamma_{\hat{n}} H \,. 
\end{equation}
The $x^n$-independence of $H$ \eqref{Assumption_eta-indep} can be realized only if 
\begin{equation}
    \exp\bigl({\overline{\cA \Gamma_{\hat{n}}}\, x^n}\bigr)\,\Gamma_{\hat{n}} \exp({\cA \Gamma_{\hat{n}}\,x^n})=   \Gamma_{\hat{n}}\,,
\end{equation}
which is equivalent to the condition
\begin{equation}
    \overline{\cA} = - \cA\,.
\end{equation}
This condition, together with the Clifford-even condition
\eqref{AG5commute}, 
allows the following structures:
\begin{equation}
    \cA^i{}_{j} \sim {\sigma_3}^i{}_{j}1  \,,\quad\mbox{  }\quad{\sigma_3}^i{}_{j}\Gamma_5\,, \quad\mbox{ or }\quad{\delta}^i_{j}\Gamma_{(2)}\,.    
\end{equation}
where we use the $SU(2)_R$ structures specified in
the previous subsection.
In particular, all three examples in \eqref{examples_A} satisfy this condition.
Therefore, the projection condition \eqref{n-projection2}, with an $x^n$-independent seed $H$~\eqref{Assumption_eta-indep},  leads to
\begin{equation}\label{n-projection3}
    \overline{H}\, \Gamma_{\hat{n}} = -\Gamma_{\hat{n}} H\,.
\end{equation}

To construct explicit solutions, we take the $SU(2)_R$ structure of $H$ to be either the identity or $\sigma_3$, as for $\mathcal A$.
We then find the following solutions to
\eqref{Assumption_Anticom}, \eqref{n-projection3},
and \eqref{Assumption_H2=1}:
\begin{equation}\label{Hsol1}
    H^i{}_{j} = \kappa\,  {\sigma_3}^i{}_{k} \cA^k{}_{j}\,, \qquad 
    \{\cA, \Gamma_{\hat{n}} \}=0\,, 
\end{equation}
\begin{equation}\label{Hsol2}
    H^i{}_{j} = \kappa\,  {\sigma_3}^i{}_{k} \cA^k{}_{j}\Gamma_5\,, \qquad 
    [\cA, \Gamma_{\hat{n}} ]=0\,.
\end{equation}
Here, $\kappa$ is a normalization constant fixed by
\eqref{Assumption_H2=1} 
\begin{equation}
    \kappa^2 \mathcal{A}^2= 1\,.
\end{equation}
The two cases \eqref{Hsol1} and \eqref{Hsol2} can be interchanged by the change of gamma matrix representation $\Gamma_A\rightarrow\i\Gamma_5\Gamma_A$, accompanied by
$\mathcal A\rightarrow-\i\mathcal A\Gamma_5$.

Note that both solutions satisfy $\overline H=H$,
$[H,\Gamma_5]=0$, and $\{H,\Gamma_{\hat n}\}=0$.
Substituting \eqref{PAnsatz} into the reality condition
\eqref{eq:projector-reality}, we obtain
\begin{equation}
    H^\dagger=H\,,
    \qquad
    \mathcal A^\dagger
    =-\mathcal A e^{2\i\beta\Gamma_5}\,,
\end{equation}
The latter condition is the condition on the background: it is precisely the condition for
the normal Killing spinor equation \eqref{RadialKSE} to preserve the reality condition~\eqref{eq:KSrealtiybeta}.  The former  condition is then automatically satisfied. The latter condition implies $[\mathcal A,\mathcal A^\dagger]=0$
by virtue of \eqref{AG5commute}.
Since $\kappa\mathcal A$ is thus a normal matrix
with eigenvalues $\pm1$, it is Hermitian.
Consequently, both solutions \eqref{Hsol1} and
\eqref{Hsol2} satisfy $H^\dagger=H$.
Thus, the projector reality condition imposes no additional restriction on $H$.
\\

\paragraph{Summary of projector solutions.}
The solutions constructed above take the common form (omitting the $SU(2)_R$ indices)
\begin{equation}
    \Pi_\pm(x^n)
    =\frac12\left(
        1\pm e^{x^n\mathcal A\Gamma_{\hat n}}H
      \right),
    \label{eq:projector-summary-master}
\end{equation}
and the conjugates  are given by
\begin{equation}
    \overline \Pi_\pm(x^n)
    =
    \begin{cases}
    \displaystyle
    \frac12\left(
        1\pm e^{-x^n\mathcal A\Gamma_{\hat n}}H
    \right),
    & \{\mathcal A,\Gamma_{\hat n}\}=0,
    \\[3mm]
    \Pi_\pm(x^n),
    & [\mathcal A,\Gamma_{\hat n}]=0.
    \end{cases}
    \label{eq:conjugate-projector-summary}
\end{equation}
Depending on the background type and the commutation
relation between $\mathcal A$ and $\Gamma_{\hat n}$,
the seed matrix $H$ is summarized as follows:
\begin{equation}
\begin{array}{c|c|c|c|c}
    \text{type}
    & (\mathcal A\Gamma_{\hat n})^2
    & \text{relation}
    & ~~\mathcal A^2~~
    & H \text{ (up to sign)}
    \\ \hline
    \multirow{2}{*}{\text{hyperbolic}}
    & \multirow{2}{*}{1}
    & \{\mathcal A,\Gamma_{\hat n}\}=0
    & -1
    & \i\sigma_3\mathcal A
    \\
    &
    & [\mathcal A,\Gamma_{\hat n}]=0
    & 1
    & -\sigma_3\mathcal A\Gamma_5
    \\ \hline
    \multirow{2}{*}{\text{compact}}
    & \multirow{2}{*}{-1}
    & \{\mathcal A,\Gamma_{\hat n}\}=0
    & 1
    & -\sigma_3\mathcal A
    \\
    &
    & [\mathcal A,\Gamma_{\hat n}]=0
    & -1
    & -\i\sigma_3\mathcal A\Gamma_5
\end{array}
    \label{eq:projector-summary-table}
\end{equation}
An overall sign of $H$ simply exchanges $\Pi_+$ and $\Pi_-$. The signs in the table are chosen such that $H$ remains unchanged under the change of gamma matrix representation relating \eqref{Hsol1} and \eqref{Hsol2}. It remains to establish compatibility with the tangential Killing spinor equations, which we address for the three backgrounds in the following subsection.

\subsection{Explicit examples and tangential compatibility }

The projector construction in the previous subsection does not, in general, guarantee tangential compatibility. Here, we present explicit expressions for the projectors on the three backgrounds in \eqref{examples_A} and verify their tangential compatibility.

\subsubsection*{Explicit projectors}
For each background, we choose $\mathcal A$ such that
$\{\mathcal A,\Gamma_{\hat n}\}=0$.
Using the results summarized in
\eqref{eq:projector-summary-master}--\eqref{eq:projector-summary-table},
we obtain the following explicit expressions.

For the $S^4$ cap, with $\mathcal A=\sigma_3\Gamma_5$,
the projectors are given by
\begin{align}
    \Pi_\pm(\theta)
    &=\frac12\left[
        1\mp
        e^{\sigma_3\Gamma_5\Gamma_{\hat n}\theta}\Gamma_5
      \right],
    \qquad
    \overline\Pi_\pm(\theta)
    =\frac12\left[
        1\mp
        e^{-\sigma_3\Gamma_5\Gamma_{\hat n}\theta}\Gamma_5
      \right].
    \label{eq:S4-projector-example}
\end{align}

For EAdS$_4$, with
$\mathcal A=\i\sigma_3\Gamma_5$, we obtain
\begin{align}
    \Pi_\pm(\rho)
    &=\frac12\left[
        1\mp
        e^{\i\sigma_3\Gamma_5\Gamma_{\hat n}\rho}\Gamma_5
      \right],
    \qquad
    \overline\Pi_\pm(\rho)
    =\frac12\left[
        1\mp
        e^{-\i\sigma_3\Gamma_5\Gamma_{\hat n}\rho}\Gamma_5
      \right].
    \label{eq:AdS4-projector-example}
\end{align}

Finally, for EAdS$_2\times S^2$, with
$\mathcal A=-\Gamma_{\hat n \hat\tau}$, we obtain
\begin{align}
    \Pi_\pm(\rho)
    &=\frac12\left[
        1\mp\i\sigma_3
        e^{\Gamma_{\hat\tau}\rho}
        \Gamma_{\hat n \hat\tau}
      \right],
    \qquad
    \overline\Pi_\pm(\rho)
    =\frac12\left[
        1\mp\i\sigma_3
        e^{-\Gamma_{\hat\tau}\rho}
        \Gamma_{\hat n \hat\tau}
      \right].
    \label{eq:AdS2S2-projector-example}
\end{align}

These projectors satisfy the reality condition
\eqref{eq:projector-reality} with the reality conventions adopted for the respective backgrounds.
They also satisfy the isometry condition
\eqref{eq:projector-isometry}, since their constituent matrices are invariant under the hypersurface isometries.

\subsubsection*{Tangential compatibility}

  We now verify the  tangential compatibility condition
\begin{equation}
    [\mathbb D_\mu,\Pi_\pm]
    =D_\mu\Pi_\pm
    -\frac{1}{2L}[\mathcal A\Gamma_\mu,\Pi_\pm]
    =0.
    \label{eq:tangential-compatibility}
\end{equation}

To see how this condition propagates along the normal
direction, we define
\begin{equation}
    T_\mu\equiv[\mathbb D_\mu,\Pi_\pm],
    \qquad
    \mathbb F_{n\mu}\equiv
    [\mathbb D_n,\mathbb D_\mu],
\end{equation}
where $\mathbb F_{n\mu}$ is the curvature of the
Killing spinor connection. The Jacobi identity and
$[\mathbb D_n,\Pi_\pm]=0$ give
\begin{equation}
    [\mathbb D_n,T_\mu]
    =
    [\mathbb F_{n\mu},\Pi_\pm].
    \label{eq:tangential-propagation}
\end{equation}
Consequently, if
\begin{equation}
    [\mathbb D_\mu,\Pi_\pm]
    \big|_{x^n=x^n_0}=0,
    \qquad
    [\mathbb F_{n\mu},\Pi_\pm]=0,
    \label{eq:tangential-seed-conditions}
\end{equation}
where the second condition holds throughout the
region under consideration,
then tangential compatibility holds on every slice connected to $x^n=x^n_0$ by normal transport.

The three backgrounds considered here are maximally supersymmetric.
Their Killing spinors locally span the relevant spinor bundle, and hence
\begin{equation}
    \mathbb F_{MN}=0.
\end{equation}
The second condition in
\eqref{eq:tangential-seed-conditions} is therefore automatic, and it suffices to verify tangential
compatibility on one regular reference slice
for each background.
\\

For the explicit projectors presented above,
the intrinsic covariant derivative along each
hypersurface vanishes,
$D_a^{(\Sigma)}\Pi_\pm=0$.
The tangential compatibility condition
\eqref{eq:tangential-compatibility} thus reduces to
\begin{equation}
    \left[
        LK_a{}^b\Gamma_{b\hat n}
        -\mathcal A\Gamma_a,
        \Pi_\pm
    \right]=0.
    \label{eq:tangential-compatibility-extrinsic}
\end{equation}

For the $S^4$ cap, choosing a regular reference slice at $x^n =\theta=\theta_0$, the projector
\eqref{eq:S4-projector-example} takes the form
\begin{equation}
    \Pi_+(\theta_0)
    =\frac12\left(
        1-\cos\theta_0\,\Gamma_5
        +\sin\theta_0\,\sigma_3\Gamma_{\hat n}
      \right).
\end{equation}
Using $K_a{}^b=L^{-1}\cot\theta_0\,\delta_a{}^b$,
the tangential compatibility condition
\eqref{eq:tangential-compatibility-extrinsic} reads
\begin{equation}
    \left[
        \cot\theta_0\,\Gamma_{a\hat n}
        -\sigma_3\Gamma_5\Gamma_a,
        \Pi_+(\theta_0)
    \right]=0.
    \label{eq:S4-seed-check}
\end{equation}
The extrinsic-curvature and algebraic contributions
to the commutator cancel.

For EAdS$_4$, we choose a regular reference
slice at $x^n= \rho=\rho_0>0$, since the constant-$\rho$ foliation degenerates at $\rho=0$.
The projector \eqref{eq:AdS4-projector-example}
takes the form
\begin{equation}
    \Pi_+(\rho_0)
    =\frac12\left(
        1-\cosh\rho_0\,\Gamma_5
        +\i\sigma_3\sinh\rho_0\,\Gamma_{\hat n}
      \right).
    \label{eq:Explicit_AdS4projector}
\end{equation}
Using $K_a{}^b=L^{-1}\coth\rho_0\,\delta_a{}^b$,
we obtain
\begin{equation}
    \left[
        \coth\rho_0\,\Gamma_{a\hat n}
        -\i\sigma_3\Gamma_5\Gamma_a,
        \Pi_+(\rho_0)
    \right]=0,
    \label{eq:AdS4-seed-check}
\end{equation}
where the two contributions to the commutator
again cancel.

For EAdS$_2\times S^2$, the projector
\eqref{eq:AdS2S2-projector-example} on a regular
reference slice at $x^n= \rho=\rho_0>0$ is
\begin{equation}
    \Pi_+(\rho_0)
    =\frac12\left[1+\i\sigma_3\left(
        \sinh\rho_0\,\Gamma_{\hat n}
        -\cosh\rho_0\,\Gamma_{\hat n\hat\tau}
      \right)\right].
\end{equation}
The only nonvanishing component of the extrinsic
curvature is
$K_{\hat\tau}{}^{\hat\tau}=L^{-1}\coth\rho_0$.
The tangential compatibility condition along
the EAdS$_2$ direction becomes
\begin{equation}
    \left[
        \coth\rho_0\,\Gamma_{\hat\tau\hat n}
        -\mathcal A\Gamma_{\hat\tau},
        \Pi_+(\rho_0)
    \right]=0,
    \label{eq:AdS2S2-seed-check}
\end{equation}
where the extrinsic-curvature and algebraic
contributions cancel. Along the $S^2$ directions, labelled by $\hat\alpha$,
the two relevant conditions hold separately,
\begin{equation}
    D_{\hat\alpha}\Pi_+=0,
    \qquad
    [\mathcal A\Gamma_{\hat\alpha},\Pi_+]=0.
\end{equation}

By \eqref{eq:tangential-propagation}, the tangential
compatibility verified on the reference slices
extends to all regular slices connected by normal
transport.
This completes the construction of the
Killing-spinor-compatible projectors for the three
backgrounds.
Since the three backgrounds are maximally supersymmetric
and the two projectors have equal rank, each projector
selects half of the bulk Killing spinors.
Useful algebraic identities for these projectors
are collected in Appendix~\ref{subsec:projector-properties}.
In the next section, we use these projectors to
construct supersymmetric bulk-plus-boundary actions.

\section{Bulk-plus-boundary chiral density formulae}\label{sec:SUSYaction}

In this section, we use the properties of the Killing-spinor-compatible projector to extend the $\mathcal{N}=2$ supersymmetric chiral density formula to curved backgrounds with boundaries, thereby constructing supersymmetric bulk-plus-boundary actions.

\subsection{Bulk chiral density and its supersymmetry variation}
We consider a pair of $\mathcal{N}=2$ chiral multiplets of Weyl weight $w=2$  
\begin{equation}
    \label{N=2Chiral}(A_\pm,\Psi^i_\pm,B^{ij}_\pm,F^\mp_{AB},\Lambda^i_\pm,\cC_\pm)\,.
\end{equation}
The two multiplets are independent in Euclidean signature. The signs on the fermionic components denote their
$\Gamma_5$ chiralities, while those on $F^\mp_{AB}$ denote their dualities. We refer the reader to Appendix~\ref{app:EuclieanN=2}
for the supersymmetry transformation rules and the relation to the Lorentzian theory.

The chiral density formula for the bulk Lagrangian is presented in  \eqref{BulkChiralDensity}. Neglecting the gravitino terms, we have the bulk actions on rigid backgrounds as
\begin{equation}\label{eq:Laction}
S^{(\pm)}_{\rm bulk}\equiv\frac{1}{2}\int{\rm d}^4 x\,
(\cL_+ \pm \cL_-)\, ,\quad e^{-1}\cL_\pm \;=\; \cC_\pm - \frac{1}{16}A_\pm\,(T^\pm_{AB})^2 ,
\end{equation}
Since there are two independent chiral multiplets, we have two combinations, $S^{(\pm)}$, which may give rise, for instance, to ordinary kinetic terms and topological terms, respectively. The chiral density formula guarantees that the supersymmetry variation of each bulk Lagrangian is a total derivative,
\begin{equation} \label{eq:thedensityformula}
e^{-1}\delta\cL_\pm \;=\; D_M\Big(-2\,\bar\ve_{i\mp}\Gamma^M\Lambda^i_\pm \;\mp\; \frac{\i}{8}\,\bar\ve_{i\mp}\Gamma^{AB}T^\pm_{AB}\Gamma^M\Psi^i_\pm\Big).
\end{equation}
The supersymmetric variation of the bulk action can be obtained if we replace \eqref{eq:thedensityformula} in the variation of \eqref{eq:Laction}, which, after integration by parts, yields:
\begin{align}
\begin{split}
    \delta S^{(+)}_{\rm bulk}= -\int{\rm d}^3 x\,\sqrt{h}\,\Big(\,\bar\ve_i\Gamma_{\hat{n}}\Lambda^i + \frac{\i}{16}\,\bar\ve_i\Gamma^{AB}T_{AB}\Gamma_{\hat{n}}\Gamma_5\Psi^i\Big), \label{eq:dLsum}\\
    \delta S^{(-)}_{\rm bulk}= -\int{\rm d}^3 x\,\sqrt{h}\,\Big(\bar\ve_i\Gamma_{\hat{n}}\Gamma_5\Lambda^i + \frac{\i}{16}\,\bar\ve_i\Gamma^{AB}T_{AB}\Gamma_{\hat{n}}\Psi^i\Big), 
    \end{split}
\end{align}
where $\ve^i=\ve^i_++\ve^i_-$ collects the two chiral halves of the Killing spinor and $\Lambda^i=\Lambda^i_++\Lambda^i_-, \, \Psi^i= \Psi^i_+ +\Psi^i_-, \, T_{AB}=T_{AB}^{+}+ T_{AB}^-$.

These boundary contributions must be canceled by the supersymmetry variation of an appropriate boundary action. To this end, we insert the projector into the boundary contributions to select the Killing spinors satisfying $\bar\varepsilon=\bar\varepsilon\,\overline\Pi_+$.
The key step in constructing the boundary action is to eliminate the explicit appearance of $\Gamma_{\hat n}$ in these contributions by using the projector identities.

For the projectors constructed in
\eqref{eq:projector-summary-master}--\eqref{eq:projector-summary-table},
choosing $\{\mathcal A,\Gamma_{\hat n}\}=0$ and taking the sign of  $H$ as listed in the table, we obtain the following identities using
\eqref{eq:normal-intertwining-properties},
\eqref{eq:Pbar-P-conversion-branch-I}, and
\eqref{eq:Pbar-P-conversion-compact-I}
in Appendix~\ref{subsec:projector-properties}:
\begin{equation}
    \overline\Pi_+\Gamma_{\hat n}
    =
    \overline\Pi_+
    \left[-
        \frac{\sigma_3}{\sin x^n}
        -\frac{\cos x^n}{\sin x^n}  \,\mathcal A
    \right]
    \label{eq:compact-key-identity}
\end{equation}
for the compact type, and
\begin{equation}
    \overline\Pi_+\Gamma_{\hat n}
    =
    \overline\Pi_+
    \left[
        \frac{\i\sigma_3}{\sinh x^n}
        +\frac{\cosh x^n}{\sinh x^n }  \,\mathcal A
    \right]
    \label{eq:hyperbolic-key-identity}
\end{equation}
for the hyperbolic type.

Using these identities, we construct the supersymmetric
boundary terms for each of the three backgrounds in the
following subsections.
We omit the $SU(2)_R$ indices for ease of notation.

\subsection{Boundary completion on an \textit{S}$^4$ cap}
\label{sec:hs4counterterms}
In this background the metric is
\begin{align}
ds^2=L^2(d\theta^2+\sin^2\theta\,d\Omega_{S^3}^2),\qquad 0\leq \theta \leq \theta_0
\end{align}
and we set the normal direction $x^n \equiv \theta$ as the polar angle to have a  boundary at a general  latitude $0<\theta_0\leq \pi/2$. Since the auxiliary tensor  $T^{AB}=0$, the  corresponding terms involving $T^{AB}$ in the bulk Lagrangian~\eqref{eq:Laction} and its supersymmetry variation~\eqref{eq:thedensityformula} are absent. The Killing spinor equation is
\begin{align}
D_M\ve\,=\frac{1}{2L}\sigma_3\,\Gamma_5\Gamma_M\ve\,,
\end{align}
corresponding to $\mathcal A=\sigma_3\Gamma_5$. 
The projectors constructed in
\eqref{eq:S4-projector-example} can be written as
\begin{equation}
\label{S4project}
\Pi_+ = \half\big(1-\cos\theta\,\Gamma_5+\sin\theta\,\sigma_3\Gamma_{\hat n}\big), \qquad
\overline \Pi_+ = \half\big(1-\cos\theta\,\Gamma_5-\sin\theta\,\sigma_3\Gamma_{\hat n}\big),
\end{equation}
The general identity \eqref{eq:compact-key-identity}
then takes the form
\begin{equation}
\overline \Pi_+\,\Gamma_{\hat n} \;=\; \overline \Pi_+\Big[-\frac{1}{\sin\theta}\,\sigma_3 \;-\; \frac{\cos\theta}{\sin\theta}\,\sigma_3\Gamma_5\Big] ,
\label{eq:hemikey}
\end{equation}
Using \eqref{eq:hemikey}, we rewrite the variations of the
bulk actions \eqref{eq:dLsum} as 
\begin{align}
\begin{split}
\delta S^{(+)}_{\rm{bulk}}
&= 
 \int
{\rm d}^3 x\,\sqrt h\,\Big(\frac{1}{\sin\theta}\bar\ve\,\sigma_3\,\Lambda + \frac{\cos\theta}{\sin\theta}\bar\ve\,\sigma_3\,\Gamma_5\Lambda\Big)
,\label{eq:hemideltaSplus}\\
\delta S^{(-)}_{\rm bulk}&= 
\int
{\rm d}^3 x\,\sqrt h\,\Big(\frac{1}{\sin\theta}\bar\ve\, \sigma_3\,\Gamma_5\Lambda + \frac{\cos\theta}{\sin\theta}\bar\ve\,\sigma_3\,\Lambda\,\Big).
 \end{split}
\end{align}
Once the boundary terms are expressed in the form \eqref{eq:hemideltaSplus}, we can now identify the candidate combinations of the component fields in the chiral multiplet \eqref{N=2Chiral} to construct the boundary action whose variations cancel those boundary terms.

We find the following boundary actions
\begin{align}
S^{(\pm)B}_{\rm bdry} &= \int
{\rm d}^3 x\,\sqrt h\,\Big[\frac{1}{2\sin\theta}\,\sigma_1\cdot (B_+\mp B_-)+ \frac{\cos\theta}{2\sin\theta}\sigma_1\cdot (B_+\pm B_-)\Big],
\label{eq:hemiSBplus}\\
S^{(\pm)A}_{\rm bdry}
&= -\int {\rm d}^3 x\,\sqrt h\,\Big[
2\frac{\cos\theta}{\sin^2\theta}\,
\mathscr{D}_{\perp}^{(3)}(A_+\mp A_-)
+\frac{1+\cos^2\theta}{\sin^2\theta}\,
\mathscr{D}_{\perp}^{(3)}(A_+\pm A_-)
\Big].
\label{eq:hemiSA}
\end{align}
where we have used the shorthand notation $\sigma_1 \cdot (B_+ \pm B_-) \equiv(\sigma_1)_{ij}(B_+\pm B_-)^{ij}$ and  introduced  the Weyl-covariant normal derivative acting on scalar fields of Weyl weight $w=2$,
\begin{equation}
    \mathscr{D}_{\perp}^{(p)}
    \equiv \partial_{\hat n}+\frac{2}{p}K_{(p)}\,,
    \label{eq:Weyl-covariant-normal-derivative}
\end{equation}
where $K_{(p)}$ denotes the partial trace of the extrinsic curvature over the $p$-dimensional tangential subspace associated with the normal-coordinate-dependent part of the induced metric.~\footnote{As we will see, the same geometric prescription applies
to all three examples considered in this paper. It would be interesting to investigate whether it extends to more general supersymmetric backgrounds.} Under a Weyl transformation $g_{MN}\rightarrow e^{2\omega}g_{MN}$,
with the tangential subspace held fixed, the partial trace transforms as
$    K_{(p)}\rightarrow e^{-\omega}
    \left(K_{(p)}+p\,\partial_{\hat n}\omega\right).$
Consequently, $\mathscr{D}_{\perp}^{(p)}$ maps a scalar of Weyl weight~$2$ to one of Weyl weight~$3$. For the $S^4$ cap background, we have $p=3$, so that
$K_{(3)}=K$, where
\begin{equation}
    K=\frac{1}{\sqrt h}\partial_{\hat n}\sqrt h
    =\frac{3}{L}\cot\theta\,.
\end{equation}
Note that 
since $B_\pm^{ij}$ and $\mathscr{D}_\perp^{(3)}A_\pm$
both have Weyl weight $3$, while $\sqrt h$ has Weyl weight $-3$, the above boundary terms have zero overall Weyl weight.

To show the supersymmetry invariance of the total actions, we begin with the following variation
\begin{align}
\begin{split}
    \delta\Big(\sigma_1 \cdot (B_++B_-)\Big) &=- 2\;\bar\ve\,\sigma_3\,\Gamma_5\Lambda \;-\; 2\bar\ve\,\sigma_3\,\Dslash\Psi \;+2\; \bar\eta\,\sigma_3\,\Gamma_5\Psi,
    \\
\delta\Big(\sigma_1\cdot (B_+-B_-)\Big) &=\; -2\bar\ve\,\sigma_3\,\Lambda \;-2\;\bar\ve\,\sigma_3\,\Dslash\Gamma_5\Psi  \;+2\; \bar\eta\,\sigma_3\,\Psi, \label{eq:dBminus}
\end{split}
\end{align}
The $\Lambda$-dependent terms of the above, with the $\theta$-dependent coefficients in \eqref{eq:hemiSBplus}, exactly cancel the boundary terms from the bulk actions~\eqref{eq:hemideltaSplus}. However, additional boundary contributions instead arise because of the second and the third terms of \eqref{eq:dBminus}. Since $\bar\eta=-L^{-1}\bar\varepsilon\sigma_3$ on $S^4$, these terms are all bilinear of  $\bar{\varepsilon}$ and $\Psi^i$  with some derivatives. As the variations of $A_\pm $ also involve the bilinear in $\bar{\varepsilon}$ and $\Psi$, 
\begin{equation}\label{eq:dApm}
    \delta (A_+ -A_-)= \bar{\varepsilon}\, \Psi \,,\qquad \delta (A_+ +A_-)= \bar{\varepsilon}\, \Gamma_5\Psi\,, 
\end{equation}
the additional boundary actions \eqref{eq:hemiSA} are natural candidates as they involve  appropriate combination of $A_\pm$ and the $\theta$-dependent coefficient with the normal derivatives. Indeed,
upon integrating by parts along the boundary and using $D_M\bar\varepsilon\Gamma^M=-2\bar\eta\Gamma_5$, the remaining terms in the variation of $S^{(\pm)B}_{\rm bdry}$ are precisely canceled by the variations of the $A$-dependent boundary actions~\eqref{eq:hemiSA}.

It is again instructive to consider the special case of the  hemisphere, $\theta_0=\pi/2$, in which the boundary  actions take a particularly simple form: 
\begin{align}
S^{(\pm)}_{\rm bdry}
= \int {\rm d}^3x\,\sqrt h\,\Big[
&\frac{1}{2}\sigma_1\cdot(B_+\mp B_-)
-\partial_{\hat n}(A_+\pm A_-)
\Big].
\label{eq:hemisphereboundaryaction}
\end{align}
In this case, the extrinsic curvature of the boundary 
vanishes, $K=0$, and the Killing-spinor-compatible 
projectors reduce to
\begin{equation}
\Pi_\pm=\frac{1}{2}(1\pm\sigma_3\Gamma_{\hat n}),
\qquad
\overline\Pi_\pm=\frac{1}{2}(1\mp\sigma_3\Gamma_{\hat n}).
\end{equation}


\subsection{Boundary completion on EAdS$_4$}\label{sec:ads4counterterms}


As in the $S^4$ cap background (Section~\ref{sec:hs4counterterms}), the metric is 
\begin{align}
ds^2=L^2(d\rho^2+\sinh^2\rho\,d\Omega_{S^3}^2)
\end{align} 
and we set the normal direction $x^n\equiv \rho $ to have a boundary at $\rho_0$, with the auxiliary tensor again vanishing, $T^{AB}=0$. The Killing spinor equation is
\begin{align}
    D_M\ve=\frac{\i}{2L}\sigma_3\Gamma_5\Gamma_M\ve\,,
\end{align}
corresponding to $\mathcal A=\i\sigma_3\Gamma_5$.  The projectors constructed in \eqref{eq:AdS4-projector-example} can be written as
\begin{equation}
\label{AdS4project}
\Pi_+ = \half\big(1-\cosh\rho\,\Gamma_5+\i\sinh\rho\,\sigma_3\Gamma_{\hat n}\big), \qquad
\overline \Pi_+ = \half\big(1-\cosh\rho\,\Gamma_5-\i\sinh\rho\,\sigma_3\Gamma_{\hat n}\big),
\end{equation}
The general identity \eqref{eq:hyperbolic-key-identity} then takes the form
\begin{equation}
    \overline\Pi_+\Gamma_{\hat n}
    =
    \overline\Pi_+\left[
        \frac{\i}{\sinh\rho}\sigma_3
        +\i \frac{\cosh\rho}{\sinh\rho}\,\sigma_3\Gamma_5
    \right].
    \label{eq:Ads4Identity}
\end{equation}
Using \eqref{eq:Ads4Identity}, we rewrite the variations of the bulk actions in \eqref{eq:dLsum} as
\begin{align}
\begin{split}
    \delta S^{(+)}_{\rm bulk}  &
    =- \int{\rm d}^3 x\,\sqrt h\;\Big(\frac{\i}{\sinh\rho}\,\bar\ve\,\sigma_3\, \Lambda + \frac{\i\cosh\rho}{\sinh\rho}\,\bar\ve\,\sigma_3\,\Gamma_5\Lambda\,\Big),
\label{eq:deltaSplus}
\\
\delta S^{(-)}_{\rm bulk} &
= -\int{\rm d}^3 x\,\sqrt h\;\Big(\frac{\i}{\sinh\rho}\,\bar\ve\,\sigma_3\,\Gamma_5\Lambda + \frac{\i\cosh\rho}{\sinh\rho}\,\bar\ve\,\sigma_3\, \Lambda\Big).
\end{split}
\end{align}
Following the same procedure as the $S^4$ cap in Section~\ref{sec:hs4counterterms}, we construct the boundary actions to cancel the above boundary terms upon the supersymmetry transformation as,
\begin{align}
S^{(\pm)B}_{ \rm{bdry}} &= -\int
{\rm d}^3 x\,\sqrt h\,\Big[\frac{\i}{2\sinh\rho}\sigma_1\cdot (B_+\mp B_-) + \frac{\i\cosh\rho}{2\sinh\rho}\sigma_1\cdot(B_+\pm B_-)\Big],\label{eq:SBplusAdS4} 
\\
S^{(\pm)A}_{\rm bdry}
&= \int {\rm d}^3x\,\sqrt h\,\bigg[
2\frac{\cosh\rho}{\sinh^2\rho}
\mathscr{D}_{\perp}^{(3)}
(A_+\mp A_-)
+\frac{\cosh^2\rho+1}{\sinh^2\rho}
\mathscr{D}_{\perp}^{(3)}
(A_+\pm A_-)
\bigg].
\label{eq:SAAdS4}
\end{align}
The $A$-dependent boundary terms are expressed in terms of the Weyl-covariant normal derivative 
defined in~\eqref{eq:Weyl-covariant-normal-derivative}.
As in the $S^4$ cap case, we have $p=3$ and
\begin{equation}
    K_{(3)}= K=\frac{1}{\sqrt h}\partial_{\hat n}\sqrt h
    =\frac{3}{L}\coth\rho\,.
\end{equation}
The above boundary terms again have zero overall
Weyl weight.

The supersymmetry invariance of the total actions follows along the same lines as in the $S^4$ cap case, using the supersymmetry variations of $B_\pm$ and $A_\pm$ given in Section~\ref{sec:hs4counterterms}, \eqref{eq:dBminus} and \eqref{eq:dApm}. The $\Lambda$-dependent terms of the bulk action \eqref{eq:deltaSplus} are canceled by the variations of the $B$-dependent boundary actions \eqref{eq:SBplusAdS4}, while the remaining $\Psi$-dependent terms are canceled by those of the $A$-dependent boundary actions \eqref{eq:SAAdS4}, upon integrating by parts along the boundary and using $D_M\bar\varepsilon\Gamma^M=-2\bar\eta\Gamma_5$ with $\bar{\eta}= -\i L^{-1}\, \bar{\varepsilon}\sigma_3\, $ for EAdS$_4$.

It is instructive to consider the asymptotic limit
$\rho\rightarrow\infty$, in which the leading terms
of the boundary actions take the following simple form: 
\begin{align}
S^{(\pm)}_{\rm bdry}
\sim \int {\rm d}^3x\,\sqrt h\,\Big[
&-\frac{\i}{2}\sigma_1\cdot (B_+\pm B_-) +\left(\partial_{\hat n}+\frac{2}{L}\right)
(A_+\pm A_-)
\Big].
\end{align}
Here, the asymptotic limit is taken at the level of the  coefficients of the component fields, and whether the  subleading terms contribute to the integrated action  depends on the asymptotic fall-off of the fields. Note that in this limit, the boundary completion of each of the two bulk actions involves only the corresponding sum or difference of the chiral multiplet components.


\subsection{Boundary completion on EAdS$_2 \,\times\,\textit{S}^{\,2}$}
\label{sec:ads2s2counterterms} 
In this background,  the metric is 
\begin{equation}
ds^2 = L^2\big(d\rho^2+\sinh^2\rho\,d\tau^2\big)
+ L^2\big(d\vartheta^2+\sin^2\vartheta\,d\varphi^2\big)\,,
\label{eq:ads2s2metric}
\end{equation}
where we set the normal direction $x^n \equiv \rho$ has a boundary located at a fixed radial coordinate
$\rho=\rho_0$. Unlike the previous two backgrounds, the auxiliary tensor $T^{AB}$ is nonvanishing, and hence
the terms involving it in the bulk actions \eqref{eq:Laction} and their variations \eqref{eq:dLsum} are nonzero. The background value of $T^{AB}$ gives rise to the Killing spinor equation 
\begin{equation}
D_M\varepsilon^i
+\frac{1}{2L}\Gamma_{\hat n \hat\tau}
\Gamma_M\varepsilon^i=0\,,
\end{equation}
corresponding to
\begin{equation}
    \mathcal A
    =-\frac{\i L}{16}T_{AB}\Gamma^{AB}
    =-\Gamma_{\hat n \hat\tau}\,.
    \label{eq:ads2s2A}
\end{equation}
The projectors constructed in
\eqref{eq:AdS2S2-projector-example} can be written as
\begin{equation}
    \begin{aligned}
        \Pi_+(\rho) &= \half\Big[1+\i\sigma_3\big(\sinh\rho\,\Gamma_{\hat n}-\cosh\rho\,\Gamma_{\hat{n}\hat{\tau}}\big)\Big]\,,
   \\
\overline\Pi_+(\rho)
&=\frac12\Big[
1-\i\sigma_3
\big(\sinh\rho\,\Gamma_{\hat n}
+\cosh\rho\,\Gamma_{\hat{n}\hat{\tau}}\big)
\Big]\,.
\label{eq:ads2s2projector} 
    \end{aligned}
\end{equation}
The general identity \eqref{eq:hyperbolic-key-identity} then takes the form
\begin{equation}
\overline\Pi_+\Gamma_{\hat n}
=\overline\Pi_+\Big[
\frac{\i}{\sinh\rho}\sigma_3
-\frac{\cosh\rho}{\sinh\rho}\Gamma_{\hat n \hat\tau}
\Big]
=\overline\Pi_+\Big[
\frac{\i}{\sinh\rho}\sigma_3
-\frac{\i L}{16}\frac{\cosh\rho}{\sinh\rho}
\Gamma^{AB}T_{AB}
\Big]\,.
\label{eq:ads2s2key}
\end{equation}
Using this identity, we rewrite the variations of the
bulk actions \eqref{eq:dLsum} as
\begin{align}
\delta S^{(+)}_{\rm bulk}
&=\int {\rm d}^3x\,\sqrt h\,\Big[
-\frac{\i}{\sinh\rho}\bar\ve\sigma_3\Lambda
+\frac{\i}{16}T_{AB}\Big(
L\frac{\cosh\rho}{\sinh\rho}\bar\ve\Gamma^{AB}\Lambda
-\bar\ve\Gamma^{AB}\Gamma_{\hat n}\Gamma_5\Psi
\Big)\Big]\,,
\label{eq:ads2s2deltaSplus}\\
\delta S^{(-)}_{\rm bulk}
&=\int {\rm d}^3x\,\sqrt h\,\Big[
-\frac{\i}{\sinh\rho}\bar\ve\sigma_3\Gamma_5\Lambda
+\frac{\i}{16}T_{AB}\Big(
L\frac{\cosh\rho}{\sinh\rho}
\bar\ve\Gamma^{AB}\Gamma_5\Lambda
-\bar\ve\Gamma^{AB}\Gamma_{\hat n}\Psi
\Big)\Big]\,.
\label{eq:ads2s2deltaminus}
\end{align}
The first term in each variation has the same structure as in the $S^4$ cap and EAdS$_4$ cases, while the
remaining terms have different gamma-matrix structures due to the nonvanishing auxiliary tensor $T_{AB}$. 

To cancel these boundary terms, we find the following boundary actions:
\begin{align}
S^{(\pm)B}_{\rm bdry}
&=-\int {\rm d}^3x\,\sqrt h\,
\frac{\i}{2\sinh\rho}
\sigma_1\cdot(B_+\mp B_-)\,,
\label{eq:SBplusADS2S2}\\
S^{(\pm)A}_{\rm bdry}
&=-\int {\rm d}^3x\,\sqrt h\,
\mathscr{D}_{\perp}^{(1)}(A_+\pm A_-)\,,
\label{eq:SAplusADS2S2}\\
S^{(\pm)TF}_{\rm bdry}
&=\mp\int {\rm d}^3x\,\sqrt h\,
\frac{\i L}{8}\frac{\cosh\rho}{\sinh\rho}
T^{AB}(F^+_{AB}\mp F^-_{AB})\,.
\label{eq:STFplusADS2S2}
\end{align}
The $A$-dependent boundary terms are again expressed in terms of the Weyl-covariant normal derivative defined in \eqref{eq:Weyl-covariant-normal-derivative}. In this case, we have $p=1$, since only the metric along the $\tau$ direction of the boundary depends on the normal coordinate $\rho$. The partial trace thus coincides with the full trace of the extrinsic curvature,
\begin{equation}
    K_{(1)}=K=\frac{1}{\sqrt h}\partial_{\hat n}\sqrt h
    =\frac{1}{L}\coth\rho\,.
\end{equation}
 Unlike the previous two backgrounds, an additional $TF$-dependent boundary term is required, while each of the $A$- and $B$-dependent boundary actions involves only one combination of the two chiral multiplet components.
Note that the factor $L$ in \eqref{eq:STFplusADS2S2}
can be identified with the background value of
$e_\rho{}^{\hat n}$. The Weyl weights of $T^{AB}$, $F^\pm_{AB}$, $\sqrt h$, and $e_\rho{}^{\hat n}$
are $1$, $3$, $-3$, and $-1$, respectively, so that the boundary term has zero overall Weyl weight.

To show the supersymmetry invariance of the total actions, we use the variations of $B_\pm$ and $A_\pm$
given in~\eqref{eq:dBminus} and~\eqref{eq:dApm}, together with the variation of $F^\mp_{AB}$ presented in~\eqref{susyChiral}, which on this background, with $\eta^i=0$, reads
\begin{align}
\begin{split}
    \delta(F^+_{AB}-F^-_{AB})
&=+\frac12\bar\varepsilon\Gamma_{AB}\Lambda -\frac12\bar\varepsilon
\slashed D\Gamma_{AB}\Gamma_5\Psi,
\\
\delta(F^+_{AB}+F^-_{AB})
&=-\frac12\bar\varepsilon\Gamma_{AB}\Gamma_5\Lambda +\frac12\bar\varepsilon
\slashed D\Gamma_{AB}\Psi.
\end{split}
\end{align}
The $\Lambda$-dependent contributions arising from the variation of the $B$- and $TF$-dependent boundary actions cancel those in the variation of the bulk  actions.  The remaining terms involve $\Psi^i$ and its covariant derivatives. Using the projector identity \eqref{eq:ads2s2key}, the contracted Killing spinor equation $D_M\bar{\varepsilon}\,\Gamma^M=0$, the covariant constancy of $T^{AB}$, and integrating by parts along the boundary, one finds that the remaining $\Psi$-dependent terms are precisely canceled by the variation of the $A$-dependent boundary actions
This establishes the supersymmetry invariance of the total bulk-plus-boundary actions.

It is instructive to consider the asymptotic limit
$\rho\rightarrow\infty$, in which the boundary actions
take a particularly simple form:
\begin{align}
S^{(\pm)}_{\rm bdry}
\sim\int {\rm d}^3x\,\sqrt h\,\Big[
&-\left(\partial_{\hat n}+\frac{2}{L}\right)
(A_+\pm A_-)
\mp\frac{\i L}{8}T^{AB}
(F^+_{AB}\mp F^-_{AB})
\Big]\,.
\label{eq:asymptoticADS2S2boundaryaction}
\end{align}
Unlike in the asymptotic limit of EAdS$_4$,
the coefficient of the $B$-dependent boundary term vanishes, while that of the $TF$-dependent term remains nonzero.
As before, the asymptotic limit is understood at the level of the coefficients of the component fields.

\subsection{Relation to the algebraic projector construction}
\label{sec:comparison-algebraic}

It is instructive to compare the boundary actions obtained above with the flat-boundary actions constructed using the algebraic projectors in \eqref{totalAction}.
For the $S^4$ cap and EAdS$_4$, the parameters of the algebraic projectors can be chosen as in \eqref{eq:Algebraic_parameterS4} and \eqref{eq:Algebraic_parameterH4}, respectively,  such that their images at the boundary coincide with those of the Killing-spinor-compatible projectors as shown in detail in Appendices~\ref{app:S4-projector} and
\ref{app:H4-projector}.

With these parameter choices, the boundary actions
\eqref{eq:hemiSBplus}--\eqref{eq:hemiSA} for the $S^4$ cap
and \eqref{eq:SBplusAdS4}--\eqref{eq:SAAdS4} for EAdS$_4$
can be expressed in the common form
\begin{align}
S^{(\pm)B}_{\rm bdry}
&=-\frac{\i}{2}\int d^3x\,\sqrt h\,
\sigma_1\cdot(e^\alpha B_+\pm e^{-\alpha}B_-),
\\
S^{(\pm)A}_{\rm bdry}
&=\int d^3x\,\sqrt h\,\Big[
e^{2\alpha}\mathscr D_\perp^{(3)}A_+
\pm e^{-2\alpha}\mathscr D_\perp^{(3)}A_-
\Big],
\end{align}
where the corresponding values of $e^\alpha$ are
\begin{equation}
e^\alpha=
\begin{cases}
\i\cot(\theta_0/2), & \text{for the $S^4$ cap},\\
\coth(\rho_0/2), & \text{for EAdS$_4$}.
\end{cases}
\end{equation}
These reproduce the form of the boundary actions
in \eqref{totalAction} with the corresponding
algebraic projector parameters, upon introducing the induced volume element and replacing the normal derivative acting on $A_\pm$ with the Weyl-covariant
normal derivative~\eqref{eq:Weyl-covariant-normal-derivative}. The latter replacement introduces an additional boundary term proportional to the extrinsic curvature.  The agreement in the algebraic structure of the boundary actions can be understood from the equality of the projector images at the boundary. Indeed, the identities \eqref{eq:hemikey} and \eqref{eq:Ads4Identity} also hold for the corresponding algebraic projectors.  Note also that the two expressions for $e^\alpha$ are related by the analytic continuation $\theta_0\rightarrow\i\rho_0$.

For EAdS$_2\times S^2$, however, no choice of the
algebraic projector parameters allows half of the
bulk Killing spinors to satisfy the boundary projection condition, as proven in
Appendix~\ref{app:H2S2-projector}.
Moreover, the nonvanishing auxiliary tensor $T^{AB}$
requires the additional boundary contribution~\eqref{eq:STFplusADS2S2}, which is absent in~\eqref{totalAction}.

\subsection{Application to  vector multiplets}
\label{sec:vectorembedding}
The bulk-plus-boundary density formulae constructed in the preceding subsections provide basic building blocks for off-shell $\mathcal{N}=2$ supersymmetric theories on manifolds with boundaries. By constructing chiral multiplets of Weyl weight $w=2$
from other supermultiplets, one can obtain their supersymmetric bulk-plus-boundary actions. As an explicit application, we consider vector multiplets.

Consider $n_v+1$ Abelian vector multiplets
\begin{equation}
    (X_\pm^I,W_M^I,\lambda^{iI},Y^{ijI})\,,
    \qquad I=0,1,\ldots,n_v\,,
\end{equation}
each consisting of two scalars, a gauge field, a gaugino, 
and an auxiliary triplet. Each vector multiplet can be 
embedded into a pair of reduced chiral multiplets of Weyl 
weight $w=1$, as reviewed in \eqref{eq:ReducedChiral-vector}.
Given two independent prepotentials $\cF^\pm(X_\pm)$, 
homogeneous of degree two,
\begin{equation}
    \cF^\pm(tX_\pm)=t^2\cF^\pm(X_\pm)\,,
\end{equation}
one can construct a pair of composite chiral multiplets 
of Weyl weight $w=2$. Following the multiplet calculus 
reviewed in Appendix~\ref{app:functionofChiral}, the 
components relevant for the boundary actions are
\begin{align}
    A_\pm\big|_{\cF}
    &=\cF^\pm(X_\pm)\,,
    \label{eq:AofG}\\
    B^{ij}_\pm\big|_{\cG}
    &=\cF^\pm_I Y^{ijI}
    \mp\half\cF^\pm_{IJ}
    \lambda^{(iI}_\pm C\lambda^{j)J}_\pm\,,
    \label{eq:BofG}\\
    F^\mp_{AB}\big|_{\cF}
    &=\cF^\pm_I\hat F^{\mp I}_{AB}
    \pm\frac18\cF^\pm_{IJ}
    \bar\lambda^I_{i\pm}\Gamma_{AB}\lambda^{iJ}_\pm\,.
    \label{eq:FofG}
\end{align}
Here, $\cF^\pm_I$ and $\cF^\pm_{IJ}$ denote the first and second derivatives with respect to $X_\pm^I$, respectively.

The supersymmetric boundary actions for the vector 
multiplets are obtained simply by substituting these 
components into the boundary density formulae:
\eqref{eq:SBplusAdS4} and \eqref{eq:SAAdS4} for EAdS$_4$;
\eqref{eq:hemiSBplus} and \eqref{eq:hemiSA} for the 
$S^4$ cap; and \eqref{eq:SBplusADS2S2},
\eqref{eq:SAplusADS2S2}, and \eqref{eq:STFplusADS2S2}
for EAdS$_2\times S^2$. The resulting bulk-plus-boundary actions are invariant under the supersymmetries selected by the corresponding Killing-spinor-compatible projectors, without
imposing boundary conditions on the vector multiplet fields.

Our construction provides a systematic derivation of
the supersymmetric boundary terms for $\mathcal{N}=2$
super Yang--Mills theory on EAdS$_4$ considered in
\cite{Bason:2025zpy}, based on the properties of the
Killing-spinor-compatible projector. For the $S^4$ cap, our result generalizes the supersymmetric constructions on the hemisphere
\cite{Gava:2016oep,Dedushenko:2018tgx,KumarGupta:2019nay,Gupta:2020eev,Bason:2023bin}
to a boundary at an arbitrary polar angle with
generically nonvanishing extrinsic curvature.
For EAdS$_2\times S^2$, our construction provides an
off-shell supersymmetric formulation of the boundary
terms relevant to the localization of the quantum entropy
function \cite{Sen:2008vm,Dabholkar:2010uh,Dabholkar:2011ec},
 and offers a framework for supersymmetrizing the boundary terms
motivated by the variational principle in \cite{Bobev:2026ije}.
We emphasize that, for the AdS backgrounds, supersymmetry
is preserved already at a finite radial cutoff, which may provide a useful starting point for a systematic
treatment of supersymmetric holographic renormalization~\cite{BenettiGenolini:2016tsn,Freedman:2016yue,An:2017ihs,Cabo-Bizet:2017xdr}.

The construction can also be extended to higher-derivative 
couplings by allowing the prepotentials to depend on the lowest component of the Weyl-squared chiral multiplet, $\widehat A_\pm=T^{\mp}_{AB}T^{\mp AB}$~\cite{Mohaupt:2000mj,deWit:2017cle}. The corresponding homogeneity condition is
\begin{equation}
    \cF^\pm(tX_\pm,t^2\widehat A_\pm)
    =t^2\cF^\pm(X_\pm,\widehat A_\pm)\,.
\end{equation}
The same bulk-plus-boundary density formulae can then
be applied to the resulting composite chiral multiplets.

Since the Weyl multiplet is frozen to a bosonic supersymmetric background in our construction, the resulting boundary actions include couplings to
its bosonic components. The extension to locally supersymmetric boundary actions with a dynamical Weyl multiplet is left for future work.


\section{Discussion}\label{sec:discussion}

 In this paper, we studied $\mathcal N=2$ supersymmetry projectors and the supersymmetric chiral bulk-plus-boundary density formula on manifolds with boundary.

We began with a family of $\mathcal N=2$ algebraic projectors parametrized by an $SU(2)_R$ unit vector $\vec v$ and a complex parameter $\alpha$.  This family generalizes the conventional constant normal projector $\frac12(1+\Gamma_{\hat n})$.  Using its algebraic intertwining properties, we constructed the $\mathcal N=2$ chiral bulk-plus-boundary density on the flat half-space.

On curved backgrounds, however, this algebraic projector family is not generally compatible with the Killing-spinor equation and therefore does not by itself select a preserved subspace from  the full bulk Killing spinors. The equatorial boundary of the
 $S^4$ cap is an exception: its vanishing extrinsic curvature  allows a constant projector to remain compatible with the Killing spinor equation. 
 Nevertheless, we found that, with suitable choices of the projector parameters $\vec v$ and $\alpha$,
nontrivial subsets of bulk Killing spinors can satisfy $\Pi_+\varepsilon=\varepsilon$ at the boundary. For the $S^4$ cap and EAdS$_4$, half of the bulk supersymmetry can be preserved in this way,  whereas this is not possible for EAdS$_2\times S^2$.

To overcome the limitations of the algebraic projectors, we developed a construction of normal-coordinate-dependent projectors that are compatible with Killing-spinor equations, such that they can select the preserved supersymmetries from the space of bulk Killing spinors. Using the properties of the projectors, we constructed the $\mathcal{N}=2$ supersymmetric bulk-boundary chiral density formula on a class of curved backgrounds with boundaries. The examples include the $S^4$ cap and EAdS$_4$, where the resulting boundary actions agree with the Weyl-covariant completion of the flat-space expressions with the corresponding algebraic projector parameters. For EAdS$_2\times S^2$, the construction yields additional boundary terms involving the auxiliary tensor. In all cases, the chiral bulk-plus-boundary action is supersymmetric off-shell without imposing boundary conditions on the chiral multiplet fields,  following the philosophy of~\cite{Belyaev:2007bg,Belyaev:2008xk}. 

Our chiral density formula provides a basic building block for constructing $\mathcal{N}=2$ off-shell supersymmetric theories on manifolds with boundary.
The vector multiplet is an explicit example studied in this paper, and its special cases reproduce the previously known boundary actions~\cite{KumarGupta:2019nay,Bason:2023bin}. Through the standard embeddings, the same density formula can be used to construct the bosonic bulk-plus-boundary sectors of both two-derivative $\mathcal{N}=2$ supergravity and higher-derivative $F$-type invariants involving Weyl-multiplet composites. 
Since the Weyl multiplet is treated as a rigid background and the gravitino is set to zero, full dynamical and fermionic completion remains to be constructed. 

A complete $\mathcal N=2$ tensor calculus with boundary requires the gravitino-dependent terms, the linear-multiplet density formula, the embedding of bulk multiplets into boundary multiplets, and the identification of the preserved boundary superalgebra.  A dynamical
gravity construction further requires the supersymmetric completion of the gravitational boundary terms, including the Gibbons--Hawking--York term.

The determination of boundary conditions is a separate problem. Supersymmetry without boundary conditions guarantees invariance of the action, but does not by itself define a well-posed variational
principle.  For each physical multiplet, the admissible boundary data must be determined from the variation of the complete action and must be closed under the preserved supersymmetry. Our construction may provide a starting point for addressing these issues on AdS backgrounds~\cite{David:2019ocd,GonzalezLezcano:2023cuh,GonzalezLezcano:2023uar,GonzalezLezcano:2024rsi,Sen:2023dps}. Separately supersymmetric intrinsic boundary invariants may also be added, so supersymmetry need not determine a unique variational problem. It would be interesting to investigate whether a full nonlinear $\mathcal N=2$ boundary completion modifies the linearized obstruction, found in minimal supergravity~\cite{Yu:2026hda}, to supersymmetrizing the conformal boundary conditions discussed by  Witten~\cite{Witten:2018lgb}.

Finally, we emphasize that our construction is not restricted to asymptotic boundaries or the equatorial boundary of a hemisphere. For the $S^4$ cap, the boundary can be placed at a general latitude, and for Euclidean AdS, the boundary can be placed  at an arbitrary finite radial cutoff.  In this regard, the resulting Killing-spinor-compatible projectors and bulk-plus-boundary densities may provide useful ingredients for supersymmetric  holographic renormalization and the derivation of the associated Ward identities~\cite{BenettiGenolini:2016tsn,Freedman:2016yue,An:2017ihs,Cabo-Bizet:2017xdr}. This would provide one of the key ingredients for supersymmetric localization on AdS backgrounds and precision tests of holography~\cite{Dabholkar:2010uh,Dabholkar:2011ec,Dabholkar:2014wpa,Gupta:2015gga,Murthy:2015yfa,Assel:2016pgi,deWit:2018dix,Jeon:2018kec,Iliesiu:2022kny,Ciceri:2023mjl,Cassani:2025sim}.

\acknowledgments

  We would like to thank  Soumya Adhikari, Abhinava Bhattacharjee, Davide Cassani, Nadav Drukker, Christopher P. Herzog, Shinji Hirano, Hun Jang, Robert de Mello Koch, Pantelis Panopoulos, Ioannis Papadimitriou, Bindusar Sahoo for useful discussions. We especially thank Madhu Mishra for her participation in the early stage of this project. This work was partially supported by the Asia Pacific Center for Theoretical Physics (APCTP), specifically, its Associate Fellow Program. I.J. acknowledges the
warm hospitality of  Hyun-Sik Jeong and Patricio Salgado-Rebolledo during his visit to the APCTP, and of Chiung Hwang during his visit to USTC. A.G.L. acknowledges the support of the program “Quantum gravity, Holography and Black Holes” with funds from the PRIN 2022 cod project PRIN
2022. MUR 2022YZ5BA2 '' Effective quantum gravity” CUP code C53D23001590006
(co-financed by the project PRIN2017, CUP code C53D23001590006), where a large part of this project was carried out at the University of Padua. A. G. L. further acknowledges The Abdus Salam International Centre for Theoretical Physics (ICTP) for hospitality during the final stages of this project.
  We acknowledge the use of ChatGPT (OpenAI) and Claude (Anthropic) as  research assistants during the preparation of this work, for symbolic verification of spinor and projector identities and for drafting and revising portions of the text, all under our direct supervision. We take full responsibility for the final content, derivations, and conclusions.

\appendix
\section{Conventions}\label{app:conventions}
\subsection{Splitting indices}
We split the curved and local indices, $M$ and $A$, into indices along the boundary and orthogonal directions as follows. 
\begin{equation}
    {M} = ({\mu}\,, n)\,, \qquad A =(a, \hat{n})\,.
\end{equation}

\subsection{Gamma matrices and spinors }\label{app:gammaMatrix}
In Euclidean four dimensions, we  have two choices of gamma matrix representation, 
\be\ba{lll}
\Gamma_{A}^{\dagger}=\Gamma_{A}\,,~&~\\
\Gamma_{A}^{*}=\Gamma_{A}^{T}= \mp C_{\pm}\Gamma_{A}C_\pm^{-1}\,,~&~C_\pm^{\dagger}=C_\pm^{-1}\,,~&~C_\pm^{T}=-C_\pm\,~\Leftrightarrow~C_\pm^{*}C_\pm=-1\,,\\
\ea\label{Egamma}\ee 
with chirality operator
\be\label{g5}
\Gamma_{5}:=\Gamma_{1234}\,.
\ee
Throughout this paper, we will use a choice $C\equiv C_-$. 

We define the symplectic Majorana conjugate 
\begin{equation}
    \bar{\psi}_{i} := \epsilon_{ij}{\psi^{j T}} C\,, \qquad \epsilon_{12}=1\,.
\end{equation}
where we choose the antisymmetric tensor $\epsilon_{12}= \epsilon^{12}=1$. In Euclidean theory, we can impose the symplectic Majorana condition 
\begin{equation}
    (\psi^i)^\dagger = \bar{\psi}_i\,.
\end{equation}

\paragraph{Useful  identity}: 
For the choice of $\Gamma_5$ in \eqref{g5}, \be
\Gamma_A\Gamma_5= \frac{1}{3!}\epsilon_{ABCD}\Gamma^{BCD}\,,~~~~\Gamma_{AB}\Gamma_5 = -\frac{1}{2}\epsilon_{ABCD}\Gamma^{CD}\,,~~~~\Gamma_{ABC}\Gamma_5= -\epsilon_{ABCD}\Gamma^D\,,
\ee
which is followed by 
\be
T^{AB\pm}\Gamma_{AB}\ve_{\mp}= 0\,,
\ee
where $T^{AB\pm}= \pm\half \epsilon^{ABCD}T_{CD}^{\pm}$. Some identities are
\begin{align}\label{eqapp:gammas}
\begin{split}
   \Gamma_{AB} \Gamma^{AB} & = - 12\,,   \quad \quad  \quad \quad \Gamma^{AB} \Gamma_C \Gamma_{AB}= \Gamma^C \Gamma_{AB
   } \Gamma_C  = 0\,, \\
   \Gamma^{CD}\Gamma_{AB}\Gamma_{CD} &= 4 \Gamma_{AB}\,,\quad \quad\quad \quad\quad \Gamma^B \Gamma_A \Gamma_B = - 2 \Gamma_A \, .
    \end{split}
\end{align}

\section{Algebraic projectors on curved backgrounds}
\label{app:curved-projectors}

In this appendix, we provide explicit Killing spinor solutions satisfying the algebraic boundary projection condition
\begin{equation}
    \left.\Pi_+\varepsilon_{\rm sel}\right|_{\partial\mathcal M}
    =
    \left.\varepsilon_{\rm sel}\right|_{\partial\mathcal M}
    \label{app:boundary-projection}
\end{equation}
on the three backgrounds discussed in Section~\ref{sec:applicability}. We also examine whether the projection of an arbitrary bulk Killing spinor satisfies the Killing spinor equations.

We recall that the algebraic projector is
\begin{equation}
    \Pi_+=\frac12\left[
        1+\i(\vec v\cdot\vec\sigma)
        (\cosh\alpha\,\Gamma_5-\sinh\alpha)
        \Gamma_{\hat n}
    \right],
    \label{app:flat-projector}
\end{equation}
where $\vec v^{\,2}=1$ and $\alpha$ may be complex.

\subsection{\textit{S}$^4$ cap}
\label{app:S4-projector}

Consider the metric
\begin{equation}
ds^2=L^2
\left(d\theta^2+\sin^2\theta\,d\Omega_{S^3}^2\right)
\end{equation}
and the Killing spinor equation
\begin{equation}
D_M\varepsilon
=\frac{1}{2L}\sigma_3\Gamma_5\Gamma_M\varepsilon.
\label{app:S4-KSE}
\end{equation}

Introducing stereographic coordinates
\begin{equation}
x^A=\tan\frac{\theta}{2}\,n^A(\Omega),
\qquad n^An_A=1,
\end{equation}
the metric becomes
\begin{equation}
ds^2=\frac{4L^2}{(1+x^2)^2}
\delta_{AB}dx^A dx^B.
\end{equation}
The general Killing spinor solution in the
corresponding orthonormal frame is
\begin{equation}
\varepsilon_{\rm full}(x)=
\frac{1}{\sqrt{1+x^2}}
\left(
1+\sigma_3\Gamma_5 x^A\Gamma_A
\right)\varepsilon_0,
\label{app:S4-full}
\end{equation}
where $\varepsilon_0$ is an arbitrary constant
spinor. Equivalently,
\begin{equation}
\varepsilon_{\rm full}(\theta,\Omega)
=
\left(
\cos\frac{\theta}{2}
+\sin\frac{\theta}{2}
\sigma_3\Gamma_5\Gamma_{\hat n}
\right)\varepsilon_0,
\label{app:S4-full-angular}
\end{equation}
where
$\Gamma_{\hat n}(\Omega)=n^A(\Omega)\Gamma_A$.
This solution satisfies both the tangential
and normal components of the bulk Killing
spinor equation.

We now place the boundary at
$\theta=\theta_0$ and choose
\begin{equation}
    \vec v=(0,0,1),
    \qquad
    \alpha=\operatorname{arcsinh}(\cot\theta_0)
    +\frac{\i\pi}{2}.
\end{equation}
Using $\operatorname{arcsinh}(\cot\theta_0)
=\log\cot(\theta_0/2)$, we can equivalently write
\begin{equation}
    e^\alpha=\i\cot\frac{\theta_0}{2}.
\end{equation}
The projector then becomes
\begin{equation}
\Pi_+^{S^4}
=\frac12\left[
1+\sigma_3
\left(
\csc\theta_0-\cot\theta_0\,\Gamma_5
\right)\Gamma_{\hat n}
\right].
\label{app:S4-Pi}
\end{equation}

Let us decompose the constant spinor as
\begin{equation}
\varepsilon_0=\varepsilon_{0+}+\varepsilon_{0-},
\qquad
\Gamma_5\varepsilon_{0\pm}
=\pm\varepsilon_{0\pm}.
\end{equation}
Choosing $\varepsilon_{0+}=0$, the general
solution \eqref{app:S4-full-angular} reduces to
\begin{equation}
\varepsilon_{\rm sel}(\theta,\Omega)
=
\left(
\cos\frac{\theta}{2}
+\sin\frac{\theta}{2}
\sigma_3\Gamma_{\hat n}
\right)\varepsilon_{0-}.
\label{app:S4-selected}
\end{equation}
Since this is a special case of the general
solution, it satisfies the full bulk Killing
spinor equation.
Using
\begin{equation}
\csc\theta_0+\cot\theta_0
=\cot\frac{\theta_0}{2},
\qquad
\csc\theta_0-\cot\theta_0
=\tan\frac{\theta_0}{2},
\end{equation}
we find
\begin{equation}
\Pi_+^{S^4}
\varepsilon_{\rm sel}\big|_{\theta_0}
=
\varepsilon_{\rm sel}\big|_{\theta_0}.
\label{app:S4-selected-result}
\end{equation}
Thus, half of the bulk Killing spinors satisfy the algebraic boundary projection condition at any latitude, even when the extrinsic curvature
\begin{equation}
K_{ab}=\frac{\cot\theta_0}{L}h_{ab}
\end{equation}
is nonzero.

These Killing spinors are precisely those selected by the Killing-spinor-compatible projector $\Pi_+$ in \eqref{eq:S4-projector-example}.
Since they span the image of each projector at every boundary point, the two projectors have the same image at the boundary, i.e.,
\begin{equation}
    \Pi_+^{S^4}\Pi_+=\Pi_+,
    \qquad
    \Pi_+\Pi_+^{S^4}=\Pi_+^{S^4},
    \qquad \text{at } \theta=\theta_0.
    \label{app:S4-image-matching}
\end{equation}
However, the two projectors are different as projection operators unless $\theta_0=\pi/2$. Indeed, applying the algebraic projector to an arbitrary bulk Killing spinor gives
\begin{equation}
\begin{aligned}
\Pi_+^{S^4}\varepsilon_{\rm full}
\big|_{\theta_0}
={}&\varepsilon_{\rm sel}\big|_{\theta_0} +\frac{\cos\theta_0}{2}
\left(
\frac{1}{\cos(\theta_0/2)}
+\frac{\sigma_3\Gamma_{\hat n}}
{\sin(\theta_0/2)}
\right)\varepsilon_{0+}.
\end{aligned}
\label{app:S4-projected-full}
\end{equation}
The second term is generally nonvanishing
and does not satisfy the tangential
Killing spinor equation. Equivalently,
\begin{equation}
\mathbb D_a
(\Pi_+^{S^4}\varepsilon_{\rm full})
=
[\mathbb D_a,\Pi_+^{S^4}]
\varepsilon_{\rm full}
\neq0
\end{equation}
for a generic Killing spinor away from the equator.

At the equator, $\theta_0=\pi/2$,
the second term in
\eqref{app:S4-projected-full} vanishes.
The algebraic projector coincides with the
Killing-spinor-compatible projector at this boundary and satisfies the tangential compatibility condition.
\subsection{EAdS$_4$ $(\mathbb{H}^4)$}
\label{app:H4-projector}

We next consider EAdS$_4$,
or hyperbolic space $\mathbb{H}^4$, with
Killing spinor equation
\begin{equation}
D_M\varepsilon
=\frac{\i}{2L}\sigma_3\Gamma_5\Gamma_M\varepsilon.
\label{app:H4-KSE}
\end{equation}

\subsubsection*{Global coordinates}
The metric is
\begin{equation}
ds^2=L^2
\left(d\rho^2+\sinh^2\rho\,d\Omega_{S^3}^2\right).
\end{equation}
Introducing ball coordinates
\begin{equation}
x^A=\tanh\frac{\rho}{2}\,n^A(\Omega),
\end{equation}
we obtain
\begin{equation}
ds^2=\frac{4L^2}{(1-x^2)^2}dx^A dx^A.
\end{equation}

The general Killing spinor solution is
\begin{equation}
\varepsilon_{\rm full}(x)
=
\frac{1}{\sqrt{1-x^2}}
\left(
1+\i\sigma_3\Gamma_5 x^A\Gamma_A
\right)\varepsilon_0.
\label{app:H4-full}
\end{equation}
Equivalently,
\begin{equation}
\varepsilon_{\rm full}(\rho,\Omega)
=
\left(
\cosh\frac{\rho}{2}
+\i\sigma_3\Gamma_5\Gamma_{\hat n}
\sinh\frac{\rho}{2}
\right)\varepsilon_0.
\label{app:H4-full-angular}
\end{equation}
where $\Gamma_{\hat n}(\Omega)=n^A(\Omega)\Gamma_A$.
This solution satisfies both the tangential and normal components of the bulk Killing spinor equation.

We now place the boundary at
$\rho=\rho_0$ and choose
\begin{equation}
\vec v=(0,0,1),
\qquad 
\alpha=\log\coth\frac{\rho_0}{2}.
\end{equation}
Equivalently, we can write
\begin{equation}
    e^\alpha=\coth\frac{\rho_0}{2},
    \qquad
    e^{-\alpha}=\tanh\frac{\rho_0}{2}.
\end{equation}
%
The projector becomes
\begin{equation}
\Pi_+^{\mathbb{H}^4}
=
\frac12\left[
1+\i\sigma_3
\left(
\coth\rho_0\,\Gamma_5
-\operatorname{csch}\rho_0
\right)\Gamma_{\hat n}
\right].
\label{app:H4-Pi}
\end{equation}
Again, we decompose
\begin{equation}
\varepsilon_0=\varepsilon_{0+}+\varepsilon_{0-},
\qquad
\Gamma_5\varepsilon_{0\pm}
=\pm\varepsilon_{0\pm}.
\end{equation}
Choosing $\varepsilon_{0+}=0$, we obtain
\begin{equation}
\varepsilon_{\rm sel}(\rho,\Omega)
=
\left(
\cosh\frac{\rho}{2}
+\i\sigma_3\Gamma_{\hat n}
\sinh\frac{\rho}{2}
\right)\varepsilon_{0-}.
\label{app:H4-selected}
\end{equation}
Using
\begin{equation}
\coth\rho_0+\operatorname{csch}\rho_0
=\coth\frac{\rho_0}{2},
\qquad
\coth\rho_0-\operatorname{csch}\rho_0
=\tanh\frac{\rho_0}{2},
\end{equation}
one finds
\begin{equation}
\Pi_+^{\mathbb{H}^4}
\varepsilon_{\rm sel}\big|_{\rho_0}
=
\varepsilon_{\rm sel}\big|_{\rho_0}.
\label{app:H4-selected-result}
\end{equation}
Thus, half of the bulk Killing spinors satisfy
the algebraic boundary projection condition,
despite the nonvanishing extrinsic curvature
\begin{equation}
K_{ab}=\frac{\coth\rho_0}{L}h_{ab}.
\end{equation}

These Killing spinors are precisely those selected by the Killing-spinor-compatible projector $\Pi_+$ in \eqref{eq:AdS4-projector-example}. Since they span the image of each projector at every
boundary point, the two projectors have the same image at the boundary, i.e.,
\begin{equation}
    \Pi_+^{\mathbb{H}^4}\Pi_+=\Pi_+,
    \qquad
    \Pi_+\Pi_+^{\mathbb{H}^4}=\Pi_+^{\mathbb{H}^4},
    \qquad \text{at } \rho=\rho_0.
    \label{app:H4-image-matching}
\end{equation}
However, they are different as projection operators. Indeed, applying the algebraic projector to an arbitrary bulk Killing spinor gives
\begin{equation}
\begin{aligned}
\Pi_+^{\mathbb{H}^4}\varepsilon_{\rm full}
\big|_{\rho_0}
={}&\varepsilon_{\rm sel}\big|_{\rho_0}
+\frac{\cosh\rho_0}{2}
\left(
\frac{1}{\cosh(\rho_0/2)}
-\frac{\i\sigma_3\Gamma_{\hat n}}
{\sinh(\rho_0/2)}
\right)\varepsilon_{0+}.
\end{aligned}
\label{app:H4-projected-full}
\end{equation}
The second term is generally nonvanishing
and does not satisfy the tangential Killing spinor equation. Equivalently,
\begin{equation}
\mathbb D_a
(\Pi_+^{\mathbb{H}^4}\varepsilon_{\rm full})
=
[\mathbb D_a,\Pi_+^{\mathbb{H}^4}]
\varepsilon_{\rm full}
\neq0
\end{equation}
for a generic Killing spinor.

\subsubsection*{Poincar\'e coordinates}
Consider
\begin{equation}
ds^2=\frac{L^2}{z^2}
\left(dz^2+dx^a dx^a\right),
\qquad z>0.
\end{equation}
We choose the outward unit normal toward $z=0$, so that $\Gamma_{\hat n}=-\Gamma_{\hat z}$. With the choice
\begin{equation}
    \vec v=(0,0,1),\qquad \alpha=0,
\end{equation}
the algebraic projector becomes
\begin{equation}
\Pi_+
=\frac12
\left(1+\i\sigma_3\Gamma_5\Gamma_{\hat n}\right).
\label{app:H4-Poincare-Pi}
\end{equation}

Let $\varepsilon_{0\pm}$ be constant spinors satisfying
\begin{equation}
\i\sigma_3\Gamma_5\Gamma_{\hat n}
\varepsilon_{0\pm}
=\pm\varepsilon_{0\pm}.
\end{equation}
The general Killing spinor solution is
\begin{equation}
\begin{aligned}
\varepsilon_{\rm full}(z,x)
={}&z^{-1/2}
\left(
\varepsilon_{0+}
-x^a\Gamma_a\Gamma_{\hat n}
\varepsilon_{0-}
\right)
+z^{1/2}\varepsilon_{0-}.
\end{aligned}
\label{app:H4-Poincare-full}
\end{equation}
Choosing $\varepsilon_{0-}=0$, we obtain
\begin{equation}
\varepsilon_{\rm sel}(z,x)
=z^{-1/2}\varepsilon_{0+},
\qquad
\Pi_+\varepsilon_{\rm sel}
=\varepsilon_{\rm sel}.
\label{app:H4-Poincare-selected}
\end{equation}
Thus, half of the bulk Killing spinors satisfy the algebraic boundary projection condition at any fixed-$z$ boundary.

However, applying the algebraic projector to an arbitrary bulk Killing spinor gives
\begin{equation}
\Pi_+\varepsilon_{\rm full}
=
z^{-1/2}
\left(
\varepsilon_{0+}
-x^a\Gamma_a\Gamma_{\hat n}
\varepsilon_{0-}
\right).
\label{app:H4-Poincare-projected}
\end{equation}
Acting with the tangential Killing spinor operator, we find
\begin{equation}
\mathbb D_{\hat a}
(\Pi_+\varepsilon_{\rm full})
=
-\frac{z^{1/2}}{L}
\Gamma_a\Gamma_{\hat n}\varepsilon_{0-},
\label{app:H4-Poincare-obstruction}
\end{equation}
which is nonzero for a generic Killing spinor.

Thus, even with constant projector parameters, the algebraic projector does not satisfy the tangential compatibility condition, although half of the bulk Killing spinors satisfy the boundary projection condition.

\subsection{EAdS$_2\times \textit{S}^{\,2}$ $(\mathbb{H}^2 \times\textit{S}^{\,2})$}
\label{app:H2S2-projector}

We consider EAdS$_2\times S^2$
with equal radii $L$ and Killing
spinor equation
\begin{equation}
\mathbb D_M\varepsilon^i
\equiv D_M\varepsilon^i
+\frac{1}{2L}\Gamma_{\hat\rho\hat\tau}
\Gamma_M\varepsilon^i=0,
\label{app:H2S2-KSE}
\end{equation}
where the $SU(2)_R$ connection vanishes.
We show that particular bulk Killing spinors satisfy the algebraic boundary projection condition with coordinate-dependent projector parameters.
However, unlike in the previous two examples, no choice of these parameters allows half of the bulk
Killing spinors to satisfy the boundary projection condition at a finite radial cutoff.

For explicit calculations, we choose
\begin{equation}
\begin{aligned}
\Gamma_{\hat\rho}&=\tau_1\otimes\mathbf1, \quad \Gamma_{\hat\tau }=\tau_2\otimes\mathbf1,\quad \Gamma_{\hat\vartheta}=\tau_3\otimes s_1,\quad
\Gamma_{\hat\varphi}=\tau_3\otimes s_2,\quad 
\Gamma_5=-\tau_3\otimes s_3,
\end{aligned}
\end{equation}
where $\tau_a$ and $s_a$ are Pauli matrices
acting on the EAdS$_2$ and $S^2$ spinor spaces,
respectively.

\subsubsection*{Global coordinates}
The metric is
\begin{equation}
ds^2=L^2\left(
d\rho^2+\sinh^2\rho\,d\tau^2
+d\vartheta^2+\sin^2\vartheta\,d\varphi^2
\right).
\end{equation}
The general local Killing spinor solution is
\begin{equation}
\begin{aligned}
\varepsilon_{\mathrm{full}}^i
={}&
\left(
e^{\frac{\rho}{2}\tau_2}
e^{\frac{\i\tau}{2}\tau_3}
\otimes
e^{-\frac{\i\vartheta}{2}s_1}
e^{\frac{\i\varphi}{2}s_3}
\right)\varepsilon_0^i,
\end{aligned}
\label{app:H2S2-full}
\end{equation}
where $\varepsilon_0^i$ are arbitrary constant
spinors.

We choose the particular constants
\begin{equation}
\begin{aligned}
\varepsilon_0^1
&=2e^{\i\,\pi /4}
\begin{pmatrix}1\\0\end{pmatrix}
\otimes
\begin{pmatrix}1\\0\end{pmatrix},\qquad
\varepsilon_0^2
=2\i e^{\i\,\pi/4}
\begin{pmatrix}0\\1\end{pmatrix}
\otimes
\begin{pmatrix}0\\1\end{pmatrix}.
\end{aligned}
\label{app:H2S2-constants}
\end{equation}
With
$C=\Gamma_{\hat\tau}\Gamma_{\hat\varphi}$
and $\epsilon_{12}=1$, they satisfy
the symplectic-Majorana reality condition
\begin{equation}
\epsilon_{ij}(\varepsilon_0^j)^T C
=(\varepsilon_0^i)^\dagger,
\end{equation}
which is preserved by the Killing
spinor solution \eqref{app:H2S2-full}.


For the algebraic projector \eqref{app:flat-projector},
we choose the parameters
\begin{equation}
\tanh\alpha
=\frac{\cos\vartheta}{\cosh\rho},
\label{app:H2S2-alpha}
\end{equation}
and
\begin{equation}
\vec v=
\frac{1}{\sqrt{\sinh^2\rho+\sin^2\vartheta}}
\begin{pmatrix}
-\cosh\rho\sin\vartheta\sin(\tau+\varphi)\\
-\cosh\rho\sin\vartheta\cos(\tau+\varphi)\\
\sinh\rho\cos\vartheta
\end{pmatrix},
\label{app:H2S2-v}
\end{equation}
which satisfy $\vec v^{\,2}=1$ and are smooth for $\rho>0$. With this choice, we find
\begin{equation}
(\Pi_+^{\mathbb{H}^2\times S^2}){}^i{}_j\varepsilon_{\rm sel}^j=\varepsilon_{\rm sel}^i,
\label{app:H2S2-selected}
\end{equation}
where $\varepsilon_{\rm sel}^i$ is the particular
solution of \eqref{app:H2S2-full} with
the constants \eqref{app:H2S2-constants}.
Thus, at least one of the eight real bulk supercharges is preserved at any constant-radius boundary $\rho=\rho_0>0$.

The corresponding Killing vector is
\begin{equation}
K^M\partial_M
=\bar\varepsilon_{{\rm sel },i}\Gamma^M\varepsilon_{\rm sel}^i\partial_M
=\frac{8}{L}
\left(\partial_\tau-\partial_\varphi\right),
\label{app:H2S2-KV}
\end{equation}
which is tangent to the boundary.
Furthermore,
\begin{equation}
\mathcal L_K\alpha=0,
\qquad
\mathcal L_K\vec v=0.
\end{equation}

\subsubsection*{Poincar\'e coordinates}
Consider the metric
\begin{equation}
ds^2=L^2\left(
d\rho^2+e^{2\rho}d\tau^2
+d\vartheta^2+\sin^2\vartheta\,d\varphi^2
\right).
\end{equation}
The general local solution of
\eqref{app:H2S2-KSE} is
\begin{equation}
\begin{aligned}
\varepsilon_{\mathrm{full}}^i
={}&
\bigg[
e^{\frac{\rho}{2}\tau_2}
\left(
1+\frac{\tau}{2}(\i\tau_3-\tau_1)
\right)
\otimes
e^{-\frac{\i\vartheta}{2}s_1}
e^{\frac{\i\varphi}{2}s_3}
\bigg]\varepsilon_0^i,
\end{aligned}
\label{app:H2S2-Poincare-full}
\end{equation}
where $\varepsilon_0^i$ are arbitrary
constant spinors.

We now choose
\begin{equation}
\begin{aligned}
\varepsilon_0^1
&=
\begin{pmatrix}1\\\i\end{pmatrix}
\otimes
\begin{pmatrix}1\\0\end{pmatrix},\qquad
\varepsilon_0^2
=
\i\begin{pmatrix}1\\ \i\end{pmatrix}
\otimes
\begin{pmatrix}0\\1\end{pmatrix}.
\end{aligned}
\label{app:H2S2-Poincare-constants}
\end{equation}
These constants satisfy the same
symplectic-Majorana reality condition
as above.
Since
\begin{equation}
\tau_2
\begin{pmatrix}1\\ \i\end{pmatrix}
=
\begin{pmatrix}1\\\i\end{pmatrix},
\qquad
(\i\tau_3-\tau_1)
\begin{pmatrix}1\\\i\end{pmatrix}=0,
\end{equation}
the particular Killing spinor reduces to
\begin{equation}
\begin{aligned}
\varepsilon_{\rm sel}^1
&=e^{\rho/2}
\begin{pmatrix}1\\ \i\end{pmatrix}
\otimes
e^{-\frac{\i\vartheta}{2}s_1}
e^{\frac{\i\varphi}{2}s_3}
\begin{pmatrix}1\\0\end{pmatrix},\qquad
\varepsilon_{\rm sel}^2
=\i e^{\rho/2}
\begin{pmatrix}1\\ \i\end{pmatrix}
\otimes
e^{-\frac{\i\vartheta}{2}s_1}
e^{\frac{\i\varphi}{2}s_3}
\begin{pmatrix}0\\1\end{pmatrix}.
\end{aligned}
\label{app:H2S2-Poincare-spinor}
\end{equation}

For the algebraic projector \eqref{app:flat-projector},
we choose the parameters
\begin{equation}
\alpha=0,
\qquad
\vec v=
\begin{pmatrix}
\sin\vartheta\cos\varphi\\
-\sin\vartheta\sin\varphi\\
\cos\vartheta
\end{pmatrix},
\label{app:H2S2-Poincare-v}
\end{equation}
which satisfy $\vec v^{\,2}=1$ and are smooth on $S^2$.
With this choice, we find
\begin{equation}
(\Pi_+^{\mathbb{H}^2\times S^2})^i{}_j
\varepsilon_{\rm sel}^j=\varepsilon_{\rm sel}^i.
\label{app:H2S2-Poincare-selected}
\end{equation}
Thus, at least one of the eight real bulk supercharges
is preserved at any constant-$\rho$ boundary.

The associated Killing vector is
\begin{equation}
K^M\partial_M
=\frac4L\partial_\tau,
\label{app:H2S2-Poincare-KV}
\end{equation}
which is again tangent to the boundary. Furthermore, the projector parameters are invariant along the flow generated by $K$,
\begin{equation}
\mathcal L_K\alpha=0,
\qquad
\mathcal L_K\vec v=0.
\end{equation}
\subsubsection*{Obstruction to half supersymmetry}
While the above examples demonstrate the existence of particular bulk Killing spinors satisfying the algebraic boundary projection condition, we now show that no choice of the projector parameters $\alpha$ and $\vec v$ allows half of the bulk Killing spinors to satisfy this condition at a finite radial cutoff.

Suppose that four linearly independent real bulk Killing spinors satisfy the algebraic boundary projection condition~ \eqref{app:boundary-projection}. Since a Killing spinor is uniquely determined by its value at a point, these Killing spinors span, after complexification, the rank-four image of $\Pi_+$ defined in~\eqref{app:flat-projector} at every boundary point.
Acting with $\mathbb D_a$ on the boundary projection condition, we therefore obtain
\begin{equation}
[\mathbb D_a,\Pi_+]\Pi_+=0.
\label{app:H2S2-half-compatibility}
\end{equation}
Using the Killing spinor operator in
\eqref{app:H2S2-KSE}, this condition becomes
\begin{equation}
[D_a,\Pi_+]\Pi_+
+\frac{1}{2L}
[\Gamma_{\hat\rho\hat\tau}\Gamma_a,\Pi_+]\Pi_+
=0.
\end{equation}

Since both $2\Pi_+-1$ and
$\Gamma_{\hat\rho\hat\tau}\Gamma_a$ are Clifford-odd, while $D_a$ preserves the Clifford parity, the commutators $[D_a,\Pi_+]$ and
$[\Gamma_{\hat\rho\hat\tau}\Gamma_a,\Pi_+]$
are Clifford-odd and Clifford-even, respectively.
Writing $\Pi_+=\frac12[1+(2\Pi_+-1)]$,
the Clifford-odd part of the above equation reads
\begin{equation}
[D_a,\Pi_+]
+\frac{1}{2L}
[\Gamma_{\hat\rho\hat\tau}\Gamma_a,\Pi_+]
(2\Pi_+-1)=0.
\end{equation}

The first term is an $SU(2)_R$ triplet, whereas
the second term is an $SU(2)_R$ singlet,
as follows from $(\vec v\cdot\vec\sigma)^2=1$.
The two terms must therefore vanish separately,
\begin{equation}
[D_a,\Pi_+]=0,
\qquad
[\Gamma_{\hat\rho\hat\tau}\Gamma_a,\Pi_+]
(2\Pi_+-1)=0.
\end{equation}
Since $(2\Pi_+-1)^2=1$, we obtain
\begin{equation}
[\Gamma_{\hat\rho\hat\tau}\Gamma_a,\Pi_+]=0,
\end{equation}
and hence
\begin{equation}
[\mathbb D_a,\Pi_+]=0.
\end{equation}

Thus, on EAdS$_2\times S^2$, the existence of four
independent real bulk Killing spinors satisfying the
algebraic boundary projection condition requires the
tangential compatibility condition to hold.
However, as shown in the discussion following
\eqref{eq:projectorcompatible}, this condition cannot
be satisfied by the algebraic projector family in
the presence of nonvanishing extrinsic curvature.
Since the constant-$\rho$ boundaries in both global
and Poincar\'e coordinates have nonvanishing extrinsic
curvature, we conclude that no choice of $\alpha$
and $\vec v$ allows half of the bulk Killing spinors
to satisfy the algebraic boundary projection condition,
even when these parameters are allowed to depend on
the boundary coordinates.

\section{Algebraic properties of the Killing-spinor-compatible projectors}

\label{subsec:projector-properties}

In this appendix, we present the algebraic properties of the Killing-spinor-compatible projectors constructed in Section~\ref{sec:Compatible-projector}.

The common properties are as follows. Besides the defining properties of the projector,
\begin{equation}
    \Pi_\pm^2=\Pi_\pm,
    \qquad
    \Pi_+\Pi_-=0,
    \qquad
    \Pi_++\Pi_-=1,
\end{equation}
and the analogous relations for $\overline \Pi_\pm$, the projectors constructed
above obey the normal-intertwining identities
\begin{equation}
    \overline \Pi_\pm\Gamma_{\hat n}
    =\Gamma_{\hat n}\Pi_\mp,
    \qquad
    \Pi_\pm\Gamma_{\hat n}
    =\Gamma_{\hat n}\overline \Pi_\mp .
    \label{eq:normal-intertwining-properties}
\end{equation}
They imply
\begin{equation}
    \overline \Pi_\pm\Gamma_{\hat n}\Pi_\pm=0,
    \qquad
    \Pi_\pm\Gamma_{\hat n}\overline \Pi_\pm=0.
    \label{eq:normal-sandwich-vanishing}
\end{equation}
For the transported solutions considered below, direct substitution also
gives
\begin{equation}
    \overline \Pi_\pm\mathcal A=\mathcal A \Pi_\pm,
    \qquad
    \Pi_\pm\mathcal A=\mathcal A\overline \Pi_\pm .
    \label{eq:A-intertwining-properties}
\end{equation}
Consequently,
\begin{equation}
    \overline \Pi_\pm\mathcal A \Pi_\mp=0,
    \qquad
    \Pi_\pm\mathcal A\overline \Pi_\mp=0.
    \label{eq:A-mixed-vanishing}
\end{equation}

Below, we present the properties depending on the type of background and the branches associated with the gamma matrix representation: 
\paragraph{Hyperbolic type.}
Consider first
\begin{equation}
    (\mathcal A\Gamma_{\hat n})^2=1,
    \qquad\text{equivalently}\qquad
    \mathcal A\Gamma_{\hat n}\mathcal A=\Gamma_{\hat n}.
    \label{eq:hyperbolic-A-condition}
\end{equation}
There are two algebraic branches:\\
(I) In the anticommuting branch  $\{\mathcal A,\Gamma_{\hat n}\}=0$: 
$\mathcal A^2=-1$ and the
projector and its conjugate are
\begin{align}
    \Pi_\pm
    &=\frac12\left[
        1\pm\i\sigma_3\left(
            \cosh\rho\,\mathcal A
            +\sinh\rho\,\Gamma_{\hat n}
        \right)
      \right],\quad
    \overline \Pi_\pm
    =\frac12\left[
        1\pm\i\sigma_3\left(
            \cosh\rho\,\mathcal A
            -\sinh\rho\,\Gamma_{\hat n}
        \right)
      \right].
    \label{eq:hyperbolic-projectors-branch-I}
\end{align}
Their useful conversion formula is
\begin{equation}
    \overline \Pi_\pm
    =\Pi_\pm\mp\i\sigma_3\sinh\rho\,\Gamma_{\hat n}
    =\Pi_\mp\pm\i\sigma_3\cosh\rho\,\mathcal A .
    \label{eq:Pbar-P-conversion-branch-I}
\end{equation}
Multiplying this relation by complementary or equal projectors gives
\begin{align}
    \overline \Pi_\pm \Pi_\mp
    &=\mp\i\sigma_3\sinh\rho\,
      \overline \Pi_\pm\Gamma_{\hat n}\Pi_\mp,
    &
    \overline \Pi_\pm \Pi_\pm
    &=\pm\i\sigma_3\cosh\rho\,
      \overline \Pi_\pm\mathcal A \Pi_\pm,
    \label{eq:sandwiches-branch-I-a}
    \\
    \Pi_\pm\overline \Pi_\mp
    &=\pm\i\sigma_3\sinh\rho\,
      \Pi_\pm\Gamma_{\hat n}\overline \Pi_\mp,
    &
    \Pi_\pm\overline \Pi_\pm
    &=\pm\i\sigma_3\cosh\rho\,
      \Pi_\pm\mathcal A\overline \Pi_\pm.
    \label{eq:sandwiches-branch-I-b}
\end{align}
{(II) In the commuting branch $[\mathcal A,\Gamma_{\hat n}]=0$:
} $\mathcal A^2=1$, and 
 the projector is
\begin{equation}
    \Pi_\pm
    =\frac12\left[
        1\mp\sigma_3\left(
            \cosh\rho\,\mathcal A\Gamma_5
            +\sinh\rho\,\Gamma_{\hat n}\Gamma_5
        \right)
      \right] = \overline{\Pi}_\pm.
    \label{eq:hyperbolic-projectors-branch-II}
\end{equation}
It satisfies
\begin{equation}
    \Pi_\pm\Gamma_5
    =\Gamma_5\Pi_\pm
      \mp\sigma_3\sinh\rho\,\Gamma_{\hat n}
    =\Gamma_5\Pi_\mp
      \mp\sigma_3\cosh\rho\,\mathcal A .
    \label{eq:Gamma5-conversion-branch-II}
\end{equation}
The corresponding sandwiched identities are
\begin{align}
    \Pi_\pm\Gamma_5\Pi_\mp
    &=\mp\sigma_3\sinh\rho\,
      \Pi_\pm\Gamma_{\hat n}\Pi_\mp,
    \nonumber\\
    \Pi_\pm\Gamma_5\Pi_\pm
    &=\mp\sigma_3\cosh\rho\,
      \Pi_\pm\mathcal A \Pi_\pm.
    \label{eq:sandwiches-branch-II}
\end{align}

\paragraph{Compact type.}
We next consider
\begin{equation}
    (\mathcal A\Gamma_{\hat n})^2=-1,
    \qquad\text{equivalently}\qquad
    \mathcal A\Gamma_{\hat n}\mathcal A=-\Gamma_{\hat n}.
    \label{eq:compact-A-condition}
\end{equation}
We consider two branches.\\
{(I) In the anticommuting branch  $\{\mathcal A,\Gamma_{\hat n}\}=0$:} $\mathcal A^2=1$, and the projector and its conjugate are
\begin{align}
    \Pi_\pm
    &=\frac12\left[
        1\mp\sigma_3\left(
            \cos\theta\,\mathcal A
            -\sin\theta\,\Gamma_{\hat n}
        \right)
      \right],\quad
    \overline \Pi_\pm
    =\frac12\left[
        1\mp\sigma_3\left(
            \cos\theta\,\mathcal A
            +\sin\theta\,\Gamma_{\hat n}
        \right)
      \right].
    \label{eq:compact-projectors-branch-I}
\end{align}
They obey
\begin{equation}
    \overline \Pi_\pm
    =\Pi_\pm\mp\sigma_3\sin\theta\,\Gamma_{\hat n}
    =\Pi_\mp\mp\sigma_3\cos\theta\,\mathcal A .
    \label{eq:Pbar-P-conversion-compact-I}
\end{equation}
The corresponding sandwiched identities are
\begin{align}
    \overline \Pi_\pm \Pi_\mp
    &=\mp\sigma_3\sin\theta\,
      \overline \Pi_\pm\Gamma_{\hat n}\Pi_\mp,
    &
    \overline \Pi_\pm \Pi_\pm
    &=\mp\sigma_3\cos\theta\,
      \overline \Pi_\pm\mathcal A \Pi_\pm,
    \label{eq:sandwiches-compact-I-a}
    \\
    \Pi_\pm\overline \Pi_\mp
    &=\pm\sigma_3\sin\theta\,
      \Pi_\pm\Gamma_{\hat n}\overline \Pi_\mp,
    &
    \Pi_\pm\overline \Pi_\pm
    &=\mp\sigma_3\cos\theta\,
      \Pi_\pm\mathcal A\overline \Pi_\pm.
    \label{eq:sandwiches-compact-I-b}
\end{align}
{(II) In the commuting branch $[\mathcal A,\Gamma_{\hat n}]=0$: }
$\mathcal A^2=-1$, and  the projector is
\begin{equation}
    \Pi_\pm
    =\frac12\left[
        1\mp\i\sigma_3\left(
            \cos\theta\,\mathcal A\Gamma_5
            -\sin\theta\,\Gamma_{\hat n}\Gamma_5
        \right)
      \right] = \overline{\Pi}_\pm.
    \label{eq:compact-projectors-branch-II}
\end{equation}
It satisfies
\begin{equation}
    \Pi_\pm\Gamma_5
    =\Gamma_5\Pi_\pm
      \pm\i\sigma_3\sin\theta\,\Gamma_{\hat n}
    =\Gamma_5\Pi_\mp
      \mp\i\sigma_3\cos\theta\,\mathcal A .
    \label{eq:Gamma5-conversion-compact-II}
\end{equation}
The corresponding sandwiched identities are
\begin{align}
    \Pi_\pm\Gamma_5\Pi_\mp
    &=\pm\i\sigma_3\sin\theta\,
      \Pi_\pm\Gamma_{\hat n}\Pi_\mp,
    \nonumber\\
    \Pi_\pm\Gamma_5\Pi_\pm
    &=\mp\i\sigma_3\cos\theta\,
      \Pi_\pm\mathcal A \Pi_\pm.
    \label{eq:sandwiches-compact-II}
\end{align}

\section{Euclidean $\mathcal{N}=2$ superconformal tensor calculus}
\label{app:EuclieanN=2}
The four-dimensional Euclidean $\mathcal{N}=2$ off-shell multiplets can be obtained from several ways: the first is starting from the  Lorentzian $\mathcal{N}=2$ \cite{deRoo:1980mm,deWit:2010za,vanZalk:2011pia,Mohaupt:2000mj} and perform  Euclideanization \cite{Jeon:2018kec},  the second  is time-like reduction from five-dimensional $\mathcal{N}=1$ theories \cite{deWit:2017cle}, and the third is Wick rotating the five-dimensional theory first~\cite{Ciceri:2023mjl} and subsequently reducing to four dimensions~\cite{Bobev:2026ije}. 
We follow the first approach. 
For the Weyl multiplet, we present only the Killing spinor equations in this appendix (we refer~\cite{Jeon:2018kec} for the details of Weyl and vector multiplets), and then present the chiral multiplet coupled to the Weyl in the consistent conventions.  We then present the rule of Euclideanization in~\ref{toSM} and the map to the another Euclidean constructions of~\cite{deWit:2017cle} in \ref{app:deWitReys}.

\subsection{Killing spinor equations}
Killing spinor equations are obtained by vanishing of supersymmetry variation of gravitino and auxiliary fermion in Weyl multiplet.
\beqa\label{MainKilling}
&&0=\delta \psi_M^i = 2\cD_M \varepsilon^i +\i\frac{1}{16} T^{AB}\Gamma_{AB}\Gamma_M  \varepsilon^i + \Gamma_M \Gamma_5 \eta^i\,,\
\eeqa
\beqa\label{KillingChi}
0= - 24\i \, \delta \chi^i = \Gamma_{AB} \Gamma^M D_{M} T^{AB} \ve^i  -24\i  D \ve^i +  T_{AB}\Gamma^{AB}\Gamma_5 \eta^i
\eeqa
and their conjugates are
\begin{equation}
    0= 
    2 \cD_{M}\bar{\varepsilon}_{i} - \i \frac{1}{16} \bar{\varepsilon}\Gamma_M \Gamma_{AB}T^{AB} + \bar{\eta}_i \Gamma_5\Gamma_M \,,
\end{equation}
\begin{equation}
    0= \bar{\varepsilon}_i  \Gamma^M \Gamma_{AB}D_M T^{AB} + 24\i D \bar{\varepsilon}_i + T_{AB}\bar{\eta}_i\Gamma_5 \Gamma^{AB}\,.
\end{equation}
Here, $T^{AB}$ and $D$ are auxiliary tensor and scalar fields in the Weyl multiplet.

\subsection{
Chiral multiplets}
The chiral and anti-chiral multiplets of Weyl weight $w$  each contain $8+8$ off-shell degrees of freedom, giving $16+16$ in total. Their component fields are
\begin{equation}
    (A_\pm\,, \Psi^i_\pm\,, B^{ij}_\pm\,, 
    F^{\mp}_{AB}\,, \Lambda^i_\pm\,, \cC_\pm)\,.
\end{equation}
Here, $F^\mp_{AB}$ are anti-self-dual and self-dual  two-forms, respectively, satisfying
\begin{equation}
    F^{\mp}_{AB}
    = \mp\frac{1}{2}\epsilon_{ABCD}F^{\mp CD}\,.
\end{equation}
The Weyl and chiral weights, as well as the fermion 
chirality and two-form duality, of the component fields 
are summarized in Table~\ref{WeightofChiral}.
{\begin{table}[h]
\begin{center}
\begin{tabular}{c|cccccc}
\hline
~&~$A_\pm$&$\Psi^i_\pm$&$B_\pm^{ij}$ &$F^\mp_{AB}$&$\Lambda^i_{\pm}$ &$\cC_\pm$ \\
\hline
$w$&~$w$&$w+\frac{1}{2}$&${w+1}$ &$w+1$&$w+\frac{3}{2}$ &$w+2$\\
$c$ &$\mp w$&$\mp(w-\frac{1}{2})$ & $\mp(w-1) $ &$\mp (w-1)$&$\mp (w-\frac{3}{2})$ &$\mp (w-2)$\\
$\text{Chirality/duality}$ & &$\pm$ && $\mp$ &$\pm$ &~
\par \par
\\
\hline
\end{tabular}
\caption{ Weyl  and chiral weights ($w$ and $c$), fermion chirality, and two-form duality  of the component fields of chiral and anti-chiral multiplets.  } 
\label{WeightofChiral}
\end{center}
\end{table}}

The supersymmetry transformations rule in the symplectic Majorana representation are given as 
\begin{eqnarray}\label{susyChiral}
\delta A_\pm &=& \pm \overline{\ve}_{i\pm} \Psi^i_\pm \nn\\
\delta \Psi^i_\pm &=& \pm  2\slashed{D} A_\pm \ve^i_\mp + B_\pm^{ij}\epsilon_{jk}\ve^k_{\pm} -\half \Gamma^{AB}F^{\mp}_{AB} \ve^i_{\pm} - 2 w  A_\pm  \eta^i_\pm \nn
\\
\delta B^{ij}_\pm &=& -2 \ve_\mp^{(i} C \slashed{D} \Psi^{j)}_\pm \mp 2 \ve^{(i}_\pm C  \Lambda^{j)}_\pm \mp 2(1-w) \eta^{(i}_\pm  C \Psi^{j)}_\pm 
\nn\\
\delta F^{\mp}_{AB}&=& \half \bar{\ve}_{k \mp}\slashed{D}\Gamma_{AB}\Psi^k_{\pm} \mp \half \bar{\ve}_{k \pm }\Gamma_{AB}  \Lambda^k_{\pm} \mp \half (1+w)\bar{\eta}_{i\pm} \Gamma_{AB} \Psi^i_{\pm}\nn
\\
 \delta \Lambda^i_\pm &=&\pm \half \Gamma^{AB}\slashed{D}F^{\mp}_{AB}\ve^i_{\mp} \pm \slashed{D} B^{ij}_{\pm}\epsilon_{jk}\ve^k_{\mp}   - \cC_\pm  \ve^i_\pm
\\
&& +  \i \frac{1}{8} 
\left[\slashed{D}A_\pm   T^{\pm}_{AB} \Gamma^{AB} +w A_\pm \slashed{D} T^\pm_{AB}\Gamma^{AB} \right]\ve^i_{\mp}\mp\frac{3}{2}
(\overline\chi_{j\mp } \Gamma^A \Psi^j_\pm )\Gamma_A \ve^i_{\mp}
\nn\\
&&  -(1+w)B^{ij}_\pm \epsilon_{jk} \eta^k_{\pm} + (1-w) \half \Gamma^{AB}F^\mp_{AB} \eta^i_\pm 
\nn\\
 \delta \cC_\pm  &=& - 2(\bar{\ve}_{i \mp}\slashed{D}\Lambda^i_{\pm}) \pm 6\,
 \bar{\ve}_{i\mp}\chi^k_\mp \epsilon_{kj}B^{ij}_\pm
\nn\\
&&\mp \i \frac{1}{8} 
\left[ (w-1)\bar{\ve}_{i\mp}\Gamma^{AB}\slashed{D}T_{AB}^{\pm}\Psi^i_{\pm} +  \bar{\ve}_{i\mp}\Gamma^{AB}T^\pm_{AB}\slashed{D}\Psi^i_\pm\right] \pm 2 w\bar{\eta}_{i\pm}\Lambda^i_{\pm}\,. \nn
\end{eqnarray}


\subsubsection*{Product of chiral multiplets}
Consider two chiral multiplets of the same chirality,
\begin{align*}
\Phi_\pm &= (A_\pm,\Psi^i_\pm,B^{ij}_\pm,
F^\mp_{AB},\Lambda^i_\pm,\mathcal{C}_\pm)\,,\quad
\phi_\pm = (a_\pm,\psi^i_\pm,b^{ij}_\pm,
f^\mp_{AB},\lambda^i_\pm,c_\pm)\,,
\end{align*}
with Weyl weights $w_1$ and $w_2$, respectively.
Their product $(\Phi\otimes\phi)_\pm$ defines a chiral 
multiplet of Weyl weight $w_1+w_2$, whose component 
fields are given by
\begin{align}
A_\pm \bigr|_{\Phi\otimes \phi} &=A_\pm a_\pm\,,\notag\\
\Psi_\pm^i \bigr|_{\Phi\otimes \phi} &=A_\pm\psi^i_\pm+a_\pm\Psi^i_\pm\,,\notag
\\
B^{ij}_\pm \bigr|_{\Phi\otimes \phi}&=  A_\pm b^{ij}_\pm+a_\pm B^{ij}_\pm\;\mp\;\Psi^{(i}_\pm C\,\psi^{j)}_\pm\,,\notag\\
F^{\mp}_{AB} \bigr|_{\Phi\otimes \phi}&=A_\pm f^\mp_{AB}+a_\pm F^\mp_{AB}\;\pm\;\frac{1}{4}\,\overline\Psi_{i\pm}\Gamma_{AB}\psi^i_\pm\,,\notag \\
\Lambda^i_{\pm } \bigr|_{\Phi\otimes \phi}&=A_\pm\lambda^i_\pm+a_\pm\Lambda^i_\pm
\notag\\
&\quad
+\half\big(B^{ij}_\pm\epsilon_{jk}\psi^k_\pm+b^{ij}_\pm\epsilon_{jk}\Psi^k_\pm\big)
+\frac{1}{4}\big(F^\mp_{AB}\Gamma^{AB}\psi^i_\pm+f^\mp_{AB}\Gamma^{AB}\Psi^i_\pm\big)\,,\notag\\
\mathcal{C}_{\pm}\bigr|_{\Phi\otimes \phi} &=A_\pm c_\pm+a_\pm\mathcal{C}_\pm
+\half\epsilon_{ik}\epsilon_{jl}B^{ij}_\pm b^{kl}_\pm
-F^\mp_{AB}f^{\mp AB}
\;\mp\;\big(\overline\Psi_{i\pm}\lambda^i_\pm+\overline\psi_{i\pm}\Lambda^i_\pm\big)\,.
\end{align}

\subsubsection*{Function of chiral multiplets }
A function $\mathcal{G}^\pm(\Phi^I_\pm)$ of chiral 
multiplets of the same chirality defines a chiral 
multiplet, provided that the function has the 
appropriate homogeneity.
We denote its derivatives by
$\mathcal{G}^\pm_I \equiv 
\partial\mathcal{G}^\pm(A_\pm)/\partial A^I_\pm$,
etc., with all derivatives evaluated at $A_\pm$.
The resulting component fields are given by
\begin{align}\label{app:functionofChiral}
A_\pm \bigr|_{\mathcal{G}} &= {\mathcal{G}^\pm}(A_\pm)\,,\notag\\
\Psi^i_\pm \bigr|_{\mathcal{G}} &= \mathcal{G}^\pm_{I}\,\Psi^{i\,I}_\pm\,,\notag\\
B^{ij}_\pm \bigr|_{\mathcal{G}} &= \mathcal{G}^\pm_{I}\,B^{ij\,I}_\pm
\;\mp\;\half \mathcal{G}^\pm_{IJ}\,\Psi^{(i\,I}_\pm C\,\Psi^{j)\,J}_\pm\,,\notag\\
F^\mp_{AB}\bigr|_{\mathcal{G}} &= \mathcal{G}^\pm_{I}\,F^{\mp\,I}_{AB}
\;\pm\;\frac18 \mathcal{G}^\pm_{IJ}\,\overline\Psi^I_{i\pm}\Gamma_{AB}\Psi^{i\,J}_\pm\,,\notag\\
\Lambda^i_\pm \bigr|_{\mathcal{G}} &= \mathcal{G}^\pm_{I}\,\Lambda^{i\,I}_\pm
+\half \mathcal{G}^\pm_{IJ}\Big[B^{ij\,I}_\pm\epsilon_{jk}\Psi^{k\,J}_\pm
+\half F^{\mp \,I}_{AB}\Gamma^{AB}\Psi^{i\,J}_\pm\Big]\notag\\
&\qquad\pm\;\frac1{48}{\mathcal{G}}^\pm_{IJK}\,\Gamma^{AB}\Psi^{i\,I}_\pm\,
\overline\Psi^J_{j\pm}\Gamma_{AB}\Psi^{j\,K}_\pm\,,\notag\\
\mathcal{C}_\pm \bigr|_{\mathcal{G}} &= {\mathcal{G}}^\pm_{I}\,\mathcal{C}^I_\pm
+\frac{1}{4}{\mathcal{G}}^\pm_{IJ}\Big[\epsilon_{ik}\epsilon_{jl}B^{ij\,I}_\pm B^{kl\,J}_\pm
-2F^{\mp\,I}_{AB}F^{\mp AB\,J}\;\pm\;4\,\overline\Lambda^I_{i\pm}\Psi^{i\,J}_\pm\Big]\notag\\
&\qquad\mp\;\frac{1}{4}{\mathcal{G}}^\pm_{IJK}\Big[\epsilon_{jk}B^{ij\,I}_\pm\overline\Psi^J_{i\pm}\Psi^{k\,K}_\pm
\;\pm\;\half\overline\Psi^I_{i\pm}F^{\mp\,J}_{AB}\Gamma^{AB}\Psi^{i\,K}_\pm\Big]\notag\\
&\qquad-\frac1{192}{\mathcal{G}}^\pm_{IJKL}\,
\overline\Psi^I_{i\pm}\Gamma_{AB}\Psi^{i\,J}_\pm\,\overline\Psi^K_{k\pm}\Gamma^{AB}\Psi^{k\,L}_\pm\,.
\end{align}

\subsubsection*{Vector multiplet as a reduced chiral multiplet}
The vector multiplet can be embedded into a reduced 
chiral multiplet of Weyl weight $w=1$ through the 
following identification:
\begin{align}\label{eq:ReducedChiral-vector}
A_\pm \bigr|_{V} &= X_\pm\,,\notag\\
\Psi^i_\pm\bigr|_{V} &= \lambda^i_\pm\,,\notag\\
B^{ij}_\pm\bigr|_{V} &= Y^{ij}\,,\notag\\
F^\mp_{AB}\bigr|_{V} &= \hat F^\mp_{AB}\,,\notag\\
\Lambda^i_\pm\bigr|_{V} &=\pm  \slashed{D}\,\lambda^i_\mp\,,\notag\\
\mathcal{C}_\pm\bigr|_{V} &= 2\,\Box_c X_\mp\;+\;\i\frac{1}{4}\,\hat F^{\pm}_{AB}T^{\pm AB}
\;-\;3\,\overline\chi_{i\mp}\lambda^i_\mp\,.
\end{align}
Here, the supercovariant field strength is defined by
\begin{align}
\hat F_{AB}&=2e_{A}{}^{M}e_{B}{}^{N}\partial_{[M}W_{N]}
-\bar\psi_{[A\,i-}\Gamma_{B]}\lambda^i_+-\bar\psi_{[A\,i+}\Gamma_{B]}\lambda^i_-\notag\\
&\quad-X_+\,\bar\psi_{[A\,i-}\psi^i_{B]-}+X_-\,\bar\psi_{[A\,i+}\psi^i_{B]+}
-\i\frac{1}{4}\big(X_+T^+_{AB}-X_-T^-_{AB}\big)\,,
\end{align}
which follows the Bianchi identity:
\begin{equation}
D^B\Big(\hat F^+_{AB}-\hat F^-_{AB}+\i\frac{1}{4}\big(X_+T^+_{AB}+X_-T^-_{AB}\big)\Big)
+\frac34\Big(\bar\chi_{i-}\Gamma_A\lambda^i_+-\bar\chi_{i+}\Gamma_A\lambda^i_-\Big)=0\,.
\label{eq:bianchi}
\end{equation}


\subsection{Bulk chiral density formula}
Supersymmetric actions for Euclidean $\cN=2$ theories  can be constructed using the chiral density formula  for (anti-)chiral multiplets of Weyl weight $w=2$:
\begin{align}\label{BulkChiralDensity}
e^{-1}\mathcal{L}_\pm \;=\;& \mathcal{C}_\pm
-\bar\psi_{Ai \mp}\Gamma^A\Lambda^i_\pm
\mp\frac{\i}{16}\,T^\pm_{AB}\,\bar\psi_{C\,i\mp}\Gamma^{AB}\Gamma^C\Psi^i_\pm
-\frac1{16} A_\pm\big(T^\pm_{AB}\big)^2\notag
\\
& \mp  \frac{1}{2}\,B^{ij}_\pm \epsilon_{jk}\,\bar\psi_{A i \mp}\Gamma^{AB}\psi^k_{B\mp}
\mp\bar\psi_{A i\mp}\psi^i_{B\mp}\Big(F^{\mp AB}\mp \frac{\i}{2}A_\pm T^{\pm AB}\Big)\notag
\\
&+\frac{1}{2} 
\epsilon^{ABCD}\,\bar\psi_{A i\mp}\psi^i_{B\mp}
\Big(\bar\psi_{C k\mp}\Gamma_D\Psi^k_{\pm}  +A_\pm \,\bar\psi_{C k\mp}\psi^k_{D\mp}\Big)\,.
\end{align}
The chiral and anti-chiral multiplets are independent  in Euclidean signature, and each density $\mathcal{L}_\pm$ is separately supersymmetric up to a total derivative. The individual densities correspond to the holomorphic  and anti-holomorphic contributions in the Lorentzian theory.

The combination
\begin{equation}
    \mathcal{L}_{\mathrm E}
    =\half\big(\mathcal{L}_++\mathcal{L}_-\big)
\end{equation}
is the Euclidean Lagrangian density obtained by Wick 
rotation of the Lorentzian theory, as in 
\eqref{WickLagrangian}, and contains the conventional 
kinetic terms.
The other combination
\begin{equation}
    \mathcal{L}^{(-)}
    =\half\big(\mathcal{L}_+-\mathcal{L}_-\big)
\end{equation}
can be used to construct supersymmetric topological terms.

For a simple illustration, consider a free Abelian vector multiplet 
in flat Euclidean space with $\mathcal{G}^\pm(X_\pm)=-\half X_\pm^2$.
Using \eqref{eq:ReducedChiral-vector}, we obtain
\begin{align}
e^{-1}\mathcal{L}_{\mathrm E}
&=2\partial_A X_+\partial^A X_-
+\frac14 F_{AB}F^{AB}
-\frac14 Y^{ij}Y_{ij}+\cdots\,,\\
e^{-1}\mathcal{L}^{(-)}
&=-\frac18\epsilon^{ABCD}F_{AB}F_{CD}+\cdots\,,
\end{align}
where the ellipses denote fermionic terms and total derivatives.
This illustrates the kinetic and topological nature of 
the two combinations, respectively.

\subsection{Symplectic Majorana basis and Euclideanization }\label{toSM}
\subsubsection*{Change of spinor basis}
Four-dimensional $\cN =2$ theories in Lorentzian signature  conventionally adopt the so-called chiral notation for spinors, to keep track of spinor chirality through placing the $SU(2)_R$ index as an upper or lower index. For instance consider two Majorana spinors $\Psi^{\Maj i}$, then the chiral projection of them are
\begin{equation}\label{Majorana}
\Psi^{\Maj i} := \frac{1}{2}(1+\Gamma_5 ) {\Psi^{\Maj i}} \,,\qquad \Psi^{\Maj}_i := \frac{1}{2}(1-\Gamma_5 ) {\Psi^{\Maj i}} \,.    
\end{equation}
The assignment of chirality to upper and lower $SU(2)_R$
indices depends on the spinor field in a given multiplet. The Majorana condition implies
\begin{equation}
(\Psi^{\Maj i})^\dagger \Gamma_0 = (\Psi^{\Maj}_i)^T C_{\Maj}\,,\qquad (\Psi^{\Maj}_i)^\dagger \Gamma_0 = (\Psi^{\Maj i})^T C_{\Maj}\,,
\end{equation}
where the charge conjugation matrix is chosen to satisfy $\Gamma_a^T = - C_{{\scriptscriptstyle{M}}} \Gamma_a C_{{\scriptscriptstyle{M}}}^{-1}$ and $C_{{\scriptscriptstyle{M}}}^T= - C_{{\scriptscriptstyle{M}}}$.

As we shall see, this notation is inconvenient in the presence of a boundary, since the boundary projector does not, in general, commute with the chirality operator.
 We therefore adopt a symplectic Majorana basis for the spinor fields. The change of basis is implemented through the following
field redefinitions. 

For spinors in Weyl multiplet,
\begin{equation}\label{SpinorWeyl}
\begin{split}
\varepsilon^{\Maj}_{i} \= +\i \epsilon_{ij} {\varepsilon}_-^{{\SM}j}\,,\qquad&\varepsilon^{\Maj i}\= \varepsilon_+^{{\SM}i}\\
\psi^{\Maj}_{\mu i}\= +\i \epsilon_{ij}{\psi}^{{\SM}j}_{\mu -}\,,\qquad&\psi^{{\Maj}i}_{\mu}\= \psi^{{\SM}i}_{\mu +}\\
\chi^{\Maj}_{i}\= +\i \epsilon_{ij}{\chi}_-^{{\SM}j}\,,\qquad&\chi^{{\Maj}i}\= \chi_+^{{\SM}i}
\\
\eta^{\Maj}_{i}\= -\i \epsilon_{ij}\eta_+^{{\SM}j}\,,\qquad&\eta^{{\Maj}i}\= {\eta}_-^{{\SM}i}
\\
\phi^{\Maj}_{\mu i}\= -\i\epsilon_{ij}\phi^{{\SM}j}_{\mu +}\,,\qquad&
\phi_{\mu}^{{\Maj}i}\= {\phi}^{{\SM}i}_{\mu-}\,,
\end{split}
\end{equation}
For spinors in chiral multiplet,
\begin{equation}\label{SpinorChiral}
    \begin{split}
        \Psi^{{\Maj}}_i \= -\epsilon_{ij}\Psi^{{\SM}j}_+\,,\qquad &\Psi^{{\Maj}i} \= \i \Psi^{{\SM}i}_-\,,
        \\
        \Lambda^{\Maj}_{i}\= -\i \epsilon_{ij}\Lambda_+^{{\SM}j}\,,\qquad&\Lambda^{{\Maj}i}\= {\Lambda}_-^{{\SM}i}\,,
    \end{split}
\end{equation}
For spinors in vector multiplet,
\begin{equation}\label{SpinorVector}
    \begin{split}
        \Omega^{\Maj}_{i}\= -\epsilon_{ij}\lambda_+^{{\SM}j}\,,\qquad& \Omega^{{\Maj}i} \= \i \lambda_-^{{\SM}i}\,.
    \end{split}
\end{equation}
At the same time, we redefine the charge conjugation matrix as
\begin{equation}
    C=-\i C_{\Maj}\Gamma_5\,,
    \qquad
    \Gamma_A^T=C\Gamma_A C^{-1}\,,
    \qquad
    C^T=-C\,.
\end{equation}

With these redefinitions, the Majorana condition
\eqref{Majorana} is converted into the symplectic
Majorana condition
\begin{equation}\label{SMconditionLor}
\overline{\Psi^{{\SM}}_\pm}_{i} : = \epsilon_{ij}(\Psi^{{\SM} j}_\pm)^T C \,,\qquad \overline{\Psi^{\SM}_{\pm}}_i = (\Psi^{{\SM} i}_{\mp})^\dagger \Gamma_0\,,
\end{equation}
with $\epsilon_{12}= 1$, where the former one is the definition of the symplectic Majorana conjugate and the latter one specifies the Lorentzian reality condition.  Analogous relations hold for all the spinors in \eqref{SpinorWeyl}--\eqref{SpinorVector}.

We combine the two chiral components into a
four-component spinor,
\begin{equation}    \Psi^{{\SM}i} = \Psi^{{\SM}i}_{ +} + \Psi^{{\SM}i}_{-}
\end{equation}
and use spinors without the $\pm$ subscript to denote
the full spinors.

\subsubsection*{Euclideanization}
An advantage of the symplectic Majorana basis is that it can be used in both Lorentzian and Euclidean signatures. To obtain the Euclidean theory, we perform the Wick rotation
\begin{equation}
    x_0^{\mathrm{Lor.}} = -\i x^{\mathrm E}_4\,.
\end{equation}
Upon Wick rotation, no further redefinition of the spinor fields is required; instead, we impose the Euclidean reality condition
\begin{equation}\label{SMconditionE}
\overline{\Psi^{{\mathrm{E}}}_\pm}_{i} : = \epsilon_{ij}\Psi^{{\mathrm{E}}\, j}_\pm C \,,\qquad \overline{\Psi^{\mathrm{}{E}}_{\pm}}_i = (\Psi^{{\mathrm{E}} \,i}_{\pm})^\dagger\,.
\end{equation}
Note that unlike Lorentzian reality condition \eqref{SMconditionLor}, which relates the spinors of opposite chirality, the Euclidean reality condition \eqref{SMconditionE} is compatible with the chirality and thus be imposed independently on each chiral component. In particular, this allows the chiral and anti-chiral multiplets to be treated as independent multiplets.

 Although the symplectic Majorana basis accommodates both signatures, we will henceforth work in Euclidean signature, motivated by applications to black hole thermodynamics and supersymmetric localization. We will also omit the superscripts distinguishing the spinor conventions whenever no ambiguity arises.

\subsubsection*{Redefinition of bosonic fields}
In addition to the fermionic field redefinitions described above, 
we adopt the following redefinitions of the bosonic fields to 
translate the Lorentzian conventions 
\cite{deRoo:1980mm,deWit:2010za,vanZalk:2011pia,Mohaupt:2000mj}
into our Euclidean conventions: \footnote{The \cite{Jeon:2018kec} uses $X$ and $\bar{X}$ for the vector multiplet scalars  without the field redefinition \eqref{eq:Redef_Boson}. }
\begin{align}\label{eq:Redef_Boson}
\epsilon^{ij}T_{AB\,ij}&=T^+_{AB}\,, &
\epsilon_{ij}T_{AB}{}^{ij}&=T^-_{AB}\,,
\notag\\[4pt]
X&=\i X_+\,, &
\bar X&=-\i X_-\,, &
F^{\mp}_{AB}&=F^{\mp}_{AB}\,, &
Y_{ij}&=\epsilon_{ik}\epsilon_{jl}Y^{kl}\,,
\notag\\[4pt]
A&=\i A_+\,, &
\bar A&=-\i A_-\,, &
\mathcal{C}&=\i\mathcal{C}_+\,, &
\overline{\mathcal{C}}&=-\i\mathcal{C}_-\,,
\notag\\[4pt]
B_{ij}&=\epsilon_{ik}\epsilon_{jl}B^{kl}_+\,, &
B^{ij}&=B^{ij}_-\,.
\end{align}
The fields on the left- and right-hand sides are understood 
to be in the Lorentzian and Euclidean conventions, respectively. The redefinitions of the vector multiplet scalars $X$ and $\bar X$ 
are accompanied by the corresponding redefinitions of the lowest 
and highest components of the chiral multiplets, namely 
$(A,\overline A)$ and $(\mathcal{C},\overline{\mathcal{C}})$, 
in accordance with the identification of the vector multiplet 
with a reduced chiral multiplet in~\eqref{eq:ReducedChiral-vector}.

A function $\mathcal{G}_{\mathrm{E}}^\pm(A_\pm)$ 
of the Euclidean chiral multiplet scalar is related to its 
Lorentzian counterpart \cite{vanZalk:2011pia} through
\begin{equation}
    \mathcal{G}^\pm_{\mathrm{E}}(A_\pm)
    \equiv \mp \i \mathcal{G}^\pm_{\text{Lor.}}(\pm\i A_\pm)\,,
    \qquad 
    \mathcal{G}^+_{\text{Lor.}}\equiv\mathcal{G}_{\mathrm{Lor.}},\quad
    \mathcal{G}^-_{\text{Lor.}}\equiv\overline{\mathcal{G}}_{\text{Lor.}}\,.
\end{equation}
Consequently, the $n$-th derivatives with respect to their 
respective arguments are related by
\begin{equation}
    \mathcal{G}^\pm_{\text{Lor.}(n)}
    =(\pm\i)^{1-n}\mathcal{G}^\pm_{{\mathrm{E}},(n)}\,.
\end{equation}
Throughout this paper, we omit the subscript $\mathrm{E}$ whenever
the Euclidean convention is understood.

The above field redefinitions are also consistent with the overall sign relating the Lorentzian and Euclidean Lagrangian densities under Wick rotation:
\begin{equation}\label{WickLagrangian}
   e^{-1} \cL_{\text{Lor.}}
    =\i\frac{1}{2}(\cC-\overline{\cC})+\cdots
    =-\frac{1}{2}(\cC_++\cC_-)+\cdots
    \equiv- e^{-1}\cL_{\text{E}}\,.
\end{equation}

\subsection{Relation to the conventions of de Wit and Reys}\label{app:deWitReys}

Our conventions for Euclidean $\cN=2$ supergravity follow those of \cite{Jeon:2018kec}, which differ from those of \cite{deWit:2017cle} in the choice of the charge conjugation matrix and the symplectic Majorana condition. Here and below, the subscript $\mathrm{DR}$ denotes
the conventions of \cite{deWit:2017cle}.

The charge conjugation matrices in the two conventions
satisfy
\begin{equation}
    \Gamma_A^T=C\Gamma_A C^{-1}
    =-C_{\mathrm{DR}}\Gamma_A C_{\mathrm{DR}}^{-1}\,,
\end{equation}
and are related by
\begin{equation}
    C=-C_{\mathrm{DR}}\Gamma_5\,.
\end{equation}
The symplectic Majorana conjugates in the two conventions  are defined as
\begin{equation}
    \bar\psi_i:=\epsilon_{ij}(\psi^j)^T C\,,
    \qquad
    \bar\psi_{\mathrm{DR},i}
    :=-\epsilon_{ij}(\psi^j_{\mathrm{DR}})^T C_{\mathrm{DR}}\,.
\end{equation}
The corresponding Euclidean reality conditions are
\begin{equation}
    \bar\psi_i=(\psi^i)^\dagger\,,
    \qquad
    \bar\psi_{\mathrm{DR},i}=(\psi^i_{\mathrm{DR}})^\dagger\,.
\end{equation}

Following \cite{Jeon:2018kec}, we redefine the  $S$-supersymmetry parameter and its associated gauge field as
\begin{equation}
    \eta^i=-\i\Gamma_5\eta^i_{\mathrm{DR}}\,.
\end{equation}
For the (anti-)chiral multiplets, we further redefine
\begin{equation}
    \Lambda^i_\pm=-\i\Gamma_5\Lambda^i_{\mathrm{DR},\pm}\,,
    \qquad
    A_\pm=\mp\i A_{\mathrm{DR},\pm}\,,
    \qquad
    \mathcal{C}_\pm=\pm\i\mathcal{C}_{\mathrm{DR},\pm}\,.
\end{equation}
In accordance with the identification of the vector
multiplet with a reduced chiral multiplet, the vector multiplet components are related by
\begin{equation}
    X_\pm=\mp\i X_{\mathrm{DR},\pm}\,,
    \qquad
    \lambda^i_\pm=\Omega^i_{\mathrm{DR},\pm}\,,
    \qquad
    Y^{ij}=-Y^{ij}_{\mathrm{DR}}\,.
\end{equation}

All other unbarred spinors in the Weyl, vector, and
(anti-)chiral multiplets, as well as the $Q$-supersymmetry parameter $\varepsilon^i$, are left unchanged. It then follows from the definitions of the symplectic Majorana conjugates that
\begin{equation}
    \bar\psi_i=\bar\psi_{\mathrm{DR},i}\Gamma_5\,,
    \qquad
    \bar\eta_i=-\i\bar\eta_{\mathrm{DR},i}\,,
    \qquad
    \bar\Lambda_{i\pm}=-\i\bar\Lambda_{\mathrm{DR},i\pm}\,,
\end{equation}
where $\psi^i$ collectively denotes the spinors that are left unchanged.

In the conventions of \cite{deWit:2017cle}, the reality property of fermionic bilinears for two Grassmann-odd spinors is given by
\begin{equation}
    \big(
    \bar\eta_{\mathrm{DR},j}
    \Gamma_{A_1\cdots A_n}\varepsilon^i_{\mathrm{DR}}
    \big)^*
    =-(-1)^n\epsilon_{jk}\epsilon^{il}
    \bar\eta_{\mathrm{DR},l}
    \Gamma_{A_1\cdots A_n}\varepsilon^k_{\mathrm{DR}}\,.
\end{equation}
where we use the convention $(\theta_1\theta_2)^*=\theta_1^*\theta_2^*$ for Grassmann numbers.

The above field redefinitions are understood at the level of the complexified theory, with the respective reality conditions imposed in each convention.

\bibliographystyle{JHEP}
\bibliography{BibFile.bib}
\end{document}